\documentclass[11pt]{article}

\usepackage[T1]{fontenc}
\usepackage{amsmath,amssymb,bm,mathtools,mathrsfs}
\numberwithin{equation}{section}
\usepackage{booktabs,array,longtable}
\usepackage{graphicx}
\usepackage{placeins}
\usepackage[margin=2.45cm]{geometry}
\usepackage[expansion=false]{microtype}
\usepackage{xcolor}
\usepackage{enumitem}
\usepackage{hyperref,comment}

\allowdisplaybreaks
\usepackage[numbers,sort&compress]{natbib}
\makeatletter
\def\BibitemShut#1{\unskip\csname bibitem#1\endcsname}
\makeatother

\usepackage{tikz}
\usetikzlibrary{arrows.meta,positioning,calc,fit}

\hypersetup{colorlinks=true,linkcolor=blue!55!black,citecolor=blue!55!black,urlcolor=blue!55!black}

\newcommand{\dif}{\mathrm d}
\newcommand{\ii}{\mathrm i}
\newcommand{\Tr}{\operatorname{Tr}}

\newcommand{\Det}{\operatorname{Det}}
\newcommand{\Schur}{\operatorname{Schur}}

\newcommand{\obs}{\mathrm{obs}}

\title{\textbf{Quantum geometry as its own coarse graining: \\a reduced LQG cosmological model}}

\author{
Renata Ferrero$^{1}$, Muxin Han$^{2,3}$, Hongguang Liu$^{4,5}$\\[0.6em]
\small $^{1}$ Institute for Theoretical Studies, ETH Zürich, 8006 Zürich, Switzerland\\
\small $^{2}$Department of Physics, Florida Atlantic University, 777 Glades Road, Boca Raton, FL 33431-0991, USA\\
\small $^{3}$Institut f\"ur Quantengravitation, Theoretische Physik III,\\
\small Friedrich-Alexander-Universit\"at Erlangen-N\"urnberg, Staudtstr.\ 7/B2, 91058 Erlangen, Germany\\
\small $^{4}$Institute for Theoretical Sciences, and Department of Physics and Astronomy, \\
\small Westlake University, Hangzhou 310030, China\\
\small $^{5}$Institute of Natural Sciences, Westlake Institute for Advanced Study, Hangzhou 310024, China
}
\date{}

\begin{document}
\maketitle

\begin{abstract}
In quantum gravity there is no background metric to give the renormalization group scale a physical meaning. We propose to define the scale, and the ordering of fluctuations relative to it, from physical geometric observables. We implement this in a homogeneous cosmological model with dust as a physical clock, motivated by reduced loop quantum gravity: the scale is set by the physical volume of the universe, and fluctuations are ordered by their frequency in dust time.

The flow acts on an effective Hamiltonian, which fixes how momentum and velocity are related; this relation changes with scale. We let the normalization of the canonical variables run and absorb the leading derivative corrections into the Hamiltonian by a field redefinition. Even a quadratic Hamiltonian then acquires a nonlinear dependence on the momentum. In the simplest nonlinear truncation, an interacting saddle separates trajectories that run in the infrared toward the Gaussian fixed point from those that end at a second, infrared attractive interacting fixed point. On the boundary where the quadratic kinetic term vanishes there is a further fixed point, at which the Lagrangian scales non-analytically in the velocity. Interacting fixed points persist when the truncation is extended up to degree sixteen, and their kinetic profiles change only slowly with the order. The fixed points and critical exponents depend on the number of cells into which the scale-setting rule divides the universe, which stays fixed along the flow. We determine how they scale when the cells are few or many.
\end{abstract}

\tableofcontents

\section{Introduction}

The Wilsonian renormalization group compares descriptions of the same system at different resolutions by progressively coarse graining its degrees of freedom.  In an ordinary quantum field theory the meaning of ``resolution'' is unambiguous: a fixed metric tells us what a wavelength is, Fourier momentum orders the modes, and a number $k$ can be interpreted as an inverse length. In quantum gravity the usual notion of RG scale becomes less straightforward, because the metric that normally defines lengths, momenta and mode decompositions is itself dynamical. Functional renormalization group (FRG) methods provide a natural framework for studying scale dependence in gravity, and form a basis of the asymptotic safety program, where non-Gaussian fixed-point structures have been found in increasingly rich truncations \cite{Reuter:1996mpg,Niedermaier:2006wt,Reuter:2012zck,Codello:2008hoy,Falls:2014yvl,Unknown:2013ewd,Percacci:2017fkn,Reuter:2019byg,Bonanno:2020grd,Pawlowski:2020vii,Bonanno:2020bil,Ferrero:2025efd,Eichhorn:2026uqj}. In these constructions, the coarse-graining scale is typically defined with respect to an auxiliary (arbitrary) background geometry, for example through the spectrum of a background Laplacian. This provides a practical notion of scale for the flow. However, this leaves open the  question of whether the RG scale can be tied directly to the physical quantum geometry itself.

We explore this possibility by separating two elements of the coarse-graining construction. The first is the physical resolution at which the effective theory is defined. The second is the operator whose spectrum orders fluctuations relative to that resolution. In a background-independent setting, both should ultimately be specified in terms of physical geometric data. This leads naturally to the relational cutoff pair  we will introduce below.
On a fixed background both are supplied by the same metric, so the distinction is hidden.  In functional approaches this two-part structure is explicit in the use of operator-valued regulators and spectrally adjusted traces \cite{Wetterich:2017sfh,Berges:2000wgy,Litim:2001bgr,Benedetti:2010trk}; in gravity, its background dependence has been analyzed through bimetric truncations, split-symmetry relations, and self-consistent backgrounds \cite{Manrique:2009udq,Manrique:2010new,Becker:2014yil,Pagani:2019dxk,Bonanno:2026iuc}.

A canonical formulation provides a natural setting for this construction. The geometry is described by phase-space observables rather than by a prescribed metric, while the Hamiltonian determines their evolution with respect to a chosen physical clock. This makes it possible to define the coarse-graining scale directly from geometric observables of the system. 
This viewpoint is natural in loop quantum gravity, where geometric quantities such as areas and volumes are themselves quantum observables \cite{Ashtekar:2004mmf,Ashtekar:2011kvf}. Relational and reduced phase space constructions also provide physical clocks and rods rather than external coordinate labels \cite{Kuchar:1991tyi,Brown:1994ndk,Thiemann:2004ecv,Giesel:2007abb,Giesel:2012hmq,Giesel:2016iqi,Sartini:2026stm}. Gravitational path integrals and effective actions have recently been formulated directly in terms of relational observables, with covariance under changes of quantum reference frame \cite{Aguilar-Gutierrez:2026svf}. Here we work in a reduced phase space and ask how the cutoff itself can be built from such observables.

The use of canonical variables can be matched with an RG description \cite{Vacca:2011fx,Vacca:2012vt,Zambelli:2015ypo}. The object that enters the quantum effective theory is a scale-dependent Hamiltonian, obtained after fluctuations above a given resolution have been coarse grained. Its dependence on the canonical variables can therefore change with the RG scale. In particular, quantum fluctuations can modify the momentum dependence of the Hamiltonian and hence the relation between momentum and physical velocity. A Hamiltonian that is quadratic in momentum at one scale need not remain quadratic at another. The RG flow thus describes how the effective canonical dynamics changes as the physical resolution is varied.

To implement this construction explicitly we use a reduced loop quantum gravity (LQG) cosmological model based on homogeneous gravity deparametrized by dust \cite{Brown:1994ndk,Husain:2011tk,Giesel:2012hmq,Giesel:2022rxi,Han:2022rsx}. The dust provides a physical clock, while the gravitational sector is described by canonical geometric observables. Earlier work derives effective homogeneous cosmological dynamics and the improved loop quantum cosmology (LQC) prescription from reduced phase space full LQG, including dynamical-lattice refinements \cite{Han:2019lqc,Han:2019improved,Han:2021lattice}. The one-loop effective action has been computed from the same coherent-state
path integral \cite{Ferrero:2025est}. The present work addresses a different question \cite{Ferrero:2025efd}, namely how the corresponding effective Hamiltonian changes with  RG resolution. The homogeneous reduction then separates the temporal and spatial ingredients of the coarse graining: the fluctuation trace is organized in frequencies conjugate to dust time, whereas the physical resolution is determined by the spatial geometry. The simplest geometric ruler is tied to the physical volume. A region of observable volume $V_{\rm obs}$ has characteristic linear size $V_{\rm obs}^{1/3}$, so that a physical resolution scale (by convention and analogy to flat spacetime, it carries the dimension of an energy) can be set by
\begin{equation}
    k_{\rm phys}\propto V_{\rm obs}^{-1/3}.
\end{equation}

At a given physical resolution, the effective dynamics is encoded in a scale-dependent Hamiltonian. We therefore work with a first-order effective action
\begin{equation}
    \Gamma_{H,k}[P,Q]
    =
    \int\!\dif T\,
    [z_kP\dot Q-H_k(P,Q)] .
\end{equation}
The momentum dependence of $H_k$ determines the relation between canonical momentum and physical velocity. A quadratic momentum dependence gives a linear relation, whereas higher powers of momentum generate nonlinear kinetic terms without introducing higher time derivatives. Coarse graining can therefore change not only the couplings of the theory, but also the form of its kinetic law.

This is what happens in the homogeneous model studied here: the flow generates a nonlinear dependence on the momentum even when the Hamiltonian is initially quadratic. The situation resembles the kinetic-function truncations studied for shift-symmetric scalar and gauge fields, in which a whole function of a kinetic invariant runs instead of a single wave-function coefficient \cite{Laporte:2022gft}. In the canonical formulation the same function appears through higher powers of the momentum.

Using the relational cutoff pair in a functional RG treatment of this model, we find two qualitatively different kinds of non-Gaussian fixed points, corresponding to different forms of the kinetic relation: fixed points with an ordinary quadratic kinetic term, and one at which the kinetic term starts at quartic order in the momentum. From a fixed point of the first kind we follow the flow toward the infrared. It approaches the Gaussian fixed point, near which the Hamiltonian is again quadratic in the momentum and the reduced dynamics takes its classical form.

In more detail, consider the simplest nonlinear truncation, in which the Hamiltonian density is a quadratic polynomial in $b^2$ and the spatial curvature is set to zero. Besides the Gaussian fixed point, the flow has interacting fixed points with a regular kinetic term, among them a saddle, $P_1$, and a fixed point that is attractive in the infrared, $P_2$. The saddle has a single relevant kinetic direction. Trajectories leaving it run in the infrared either toward the Gaussian fixed point, near which the Hamiltonian is again quadratic in the momentum, or to $P_2$. A further fixed point sits on the boundary where the quadratic kinetic term vanishes; there the Lagrangian scales non-analytically in the velocity.

At higher orders we follow two sequences of fixed points, for odd and for even polynomial degree, up to degree sixteen. Within each sequence the kinetic function changes only slowly with the order, and the two sequences approach each other. Whether they converge to the same fixed function remains open.

The scale-setting rule leaves one dimensionless parameter free: the number of cells $\widetilde v$ into which the region is divided, which stays constant along the flow. In Sec.~\ref{sec:volume-dependence-main} we follow the fixed points as this number is varied. At degree two, $P_1$ and $P_2$ merge at a specific number of cells. For few cells all kinetic couplings become proportional to $\widetilde v$. 

Finally, we include spatial curvature  in the stability analysis: we add  curvature-dependent terms, and ask whether they grow or decay along the flow. Relevant curvature perturbations are present at every order studied, but their number changes with the order, and at isolated values of $\widetilde v$ the curvature flow becomes singular. We therefore regard the curvature sector as preliminary.

\bigskip

The paper is organized as follows. Section~\ref{sec:problem} reviews coarse graining in field theory and in gravity and explains, with a simple wave-function-renormalization example, why one must distinguish physical couplings from field-normalization conventions. Section~\ref{sec:relational} constructs the relational scale and the spectral ordering, and separates the coarse-graining scale from the microscopic scale of a discrete geometry. Section~\ref{sec:theoryspace} introduces the canonical theory space: it relates the Hamiltonian to its Lagrangian image, explains why higher powers of the momentum describe nonlinear kinetic terms and not higher time derivatives, and defines the running normalization of the canonical variables. Section~\ref{sec:scope} applies the construction to the reduced LQG cosmological model. We set up the model and the flow equation in Secs.~\ref{sec:cosmo-setup-main} and~\ref{sec:homogeneous-flow-main}, determine the fixed points and their critical exponents in Sec.~\ref{sec:fixed-points-main}, and study their dependence on the number of cells in Sec.~\ref{sec:volume-dependence-main}. Section~\ref{sec:discussion-main} summarizes the results and the open problems. Appendix~\ref{app:hamiltonian-lagrangian} gives the details of the Hamiltonian--Lagrangian correspondence, and Appendix~\ref{app:projection-source} derives the flow equation.

\section{Coarse graining and physical theory space}
\label{sec:problem}

Our starting point is the coarse-graining operation itself. To compare effective descriptions at different resolutions, one must specify what sets the physical scale and how fluctuations are ordered relative to it. In the FRG these roles are played by the cutoff scale and the spectral operator entering the regulator. A further issue is how the flow is represented in theory space and where the physical information sits. The effective action contains both physical information and redundant directions associated with field redefinitions or normalization conventions. To extract a physical RG flow, the projection should therefore be formulated in terms of operators that parametrize physically distinct directions in theory space. This section separates these ingredients within the standard FRG framework. Section~\ref{sec:relational}
then reconstructs the cutoff from quantum geometry, while
Sec.~\ref{sec:theoryspace} specifies the canonical theory space on which the
resulting flow acts.

\subsection{Coarse graining in gravity}
\label{subsec:coarse-graining}

Wilsonian renormalization describes how an effective theory changes when one
changes the scale at which it is defined \cite{Wilson:1974uab}. Its physical origin is Kadanoff's
block-spin picture \cite{Kadanoff:1966qda}: on a lattice, one replaces many
microscopic spins inside a small block by a smaller number of coarse variables,
thereby obtaining a new description at lower resolution. Iterating this
transformation produces a flow on the space of couplings. The underlying idea is
therefore to compare descriptions that differ in resolution. One integrates out,
or averages over, fluctuations that are too short-wavelength to be resolved at a
given scale and asks how the couplings in the effective description must change
so that long-distance physics is unchanged. Equivalently, the RG scale labels the
resolution of the effective description. Modes with wavelengths shorter than this
resolution are not kept as independent variables; their effect is encoded in the
couplings multiplying the operators that remain in the effective action.

In ordinary flat-space field theory this idea is implemented in a particularly
simple way. A fixed metric assigns a physical wavelength to every Fourier mode.
The distinction between ``fast'' and ``slow'' fluctuations is then the
distinction between large and small momenta. A momentum cutoff $\Lambda$, or a
running scale $k$, has an immediate operational meaning because momenta,
wavelengths, and physical distances are all measured with respect to the same
background geometry. The Wilsonian picture therefore looks as if the RG scale
were simply a number with dimensions of momentum. In the following, we will explain better its physical meaning.

Inspired by this Wilsonian picture, the functional renormalization group 
\cite{Wetterich:2017sfh,Reuter:1994sll,Berges:2000wgy,Litim:2001bgr} has been
developed. In a sharp Wilsonian step one integrates out a
shell of microscopic modes and obtains a new Wilsonian action for the remaining
modes. In the FRG the central object is instead a scale-dependent action, the
effective average action $\Gamma_k$. It is obtained by adding to the bare action a
scale-dependent quadratic regulator and defining a modified Legendre transform.
The object that flows is $\Gamma_k$, which interpolates between a microscopic
action at large $k$ and the full quantum effective action as $k\to0$. Its flow
equation \cite{Wetterich:2017sfh} takes the exact form
\begin{equation}
	\partial_t \Gamma_k
	=
	\frac{1}{2}\text{Tr}
	\left[
	\left(\Gamma_k^{(2)}+R_k\right)^{-1}
	\partial_t R_k
	\right],
	\qquad t=\log k,
	\label{eq:wetterich}
\end{equation}
where $\Gamma_k^{(2)}$ is the second functional derivative of $\Gamma_k$ and the
trace runs over fluctuation modes. The regulator $R_k$ is usually chosen as a
momentum-dependent mass term. It suppresses modes below the scale $k$ and leaves
modes above that scale essentially unaffected. In this way the effective action
is constructed scale by scale.

\bigskip
For the present discussion the important point is that the regulator contains two
ingredients, although in flat space they are hidden in a single symbol. First, it
contains a scale $k$, which fixes the resolution at which the effective theory is
being probed. Second, it contains an operator whose spectrum orders the modes. In
standard applications this operator is a background Laplacian $\bar \Delta$, or the kinetic
operator derived from it. Schematically one writes
\begin{equation}
	R_k = R_k(\bar\Delta/k^2),
	\label{eq:standard-regulator}
\end{equation}
and the regulator profile is a function of the dimensionless ratio
$\bar\Delta/k^2$. The scale and the mode-ordering operator therefore play
logically different roles: $k$ says where the cutoff is placed, while
$\bar\Delta$ says which fluctuations are being compared to it.

On a fixed, flat background this distinction is harmless. The background metric defines both the physical length
associated with the scale $k^{-1}$ and the spectrum of the Laplacian used to
order fluctuations. The same structure tells us what a wavelength is, what a
momentum is, and which modes are above or below the cutoff. For this reason the
FRG can be described as a momentum-shell coarse graining, with a single scale
doing all the work.
With dynamical geometry, the physical resolution and the ordering operator
each require a prescription. The relational cutoff pair of
Sec.~\ref{sec:relational} specifies both.
\bigskip

It is useful to separate the Wilsonian idea from the special role of momentum in flat space. Momentum shells are not the essence of coarse graining; they are one
convenient realization of it when a plane-wave momentum space is available. On a
curved  background there may be no well-defined momentum shell, but
there can still be an invariant ordering of fluctuations by the spectrum of a
covariant kinetic operator.

This point has been emphasized recently for a scalar theory on a three-sphere
$S^3$ of radius $a$ \cite{Bonanno:2026jpu}, where the modes are ordered by the spectrum
of the covariant Laplacian and the physical resolution is measured by the
dimensionless combination $k\,a$ rather than by a flat-space momentum shell.
The construction recovers the Wilson--Fisher fixed point on a sphere, with the flat-space result emerging when the sphere is large compared with
the coarse-graining scale.

A Wilsonian interpretation can therefore survive without flat momentum space,
provided the cutoff is defined intrinsically by the spectral data of the system.
This is  encouraging for what follows. However, in the $S^3$ example the metric, the radius $a$, and the
Laplacian spectrum are fixed background data. The cutoff is intrinsic to that
background geometry, but the geometry itself is not dynamical. The spectral
operator that orders the modes is not an operator on quantum geometry, and the
scale-setting variable is not a phase-space observable whose value changes from
one geometry to another.

\bigskip

Gravity changes the problem further. The metric is not an external
structure: it is one of the fields being integrated over. There is no fixed
geometry with respect to which one can define an invariant coordinate length,
coordinate volume, or coordinate momentum. The geometry that converts coordinate
distances into physical distances is itself dynamical. In a quantum theory of
gravity, areas, volumes, proper distances, and spectra of geometric operators are
not background data; they are observables, or operators, of the theory.

The background-field formulation of the gravitational FRG addresses part of this difficulty by introducing a background metric $\bar g_{\mu\nu}$ \cite{Reuter:1996mpg} and constructing the regulator from the spectrum of the corresponding background Laplacian. This provides a powerful calculational framework and underlies much of the evidence for asymptotic safety \cite{Reuter:2012zck}. At the endpoints of the flow the interpretation is  clear: in the infrared, $k\to0$, the regulator is removed and the full effective action is recovered, while in the ultraviolet the flow is anchored at the microscopic action or, in the asymptotic safety scenario, at a UV fixed point.

The intermediate regime is more subtle, and it is there that the physical meaning of the coarse graining is encoded. At finite $k$ the regulator treats the background and the fluctuation field differently and therefore breaks the split symmetry relating different decompositions of the full metric. The effective average action then depends separately on $\bar g_{\mu\nu}$ and on the metric fluctuations. This dependence is constrained by the modified Nielsen identities, or equivalently split-Ward identities, which relate background and fluctuation derivatives of $\Gamma_k$ and contain explicit regulator contributions \cite{Pawlowski:2003sk,Donkin:2012ud,Safari:2015dva,Ihssen:2026ucr}. These contributions vanish with the regulator as $k\to0$; at finite $k$ they record the background dependence introduced by the coarse graining.

In practice these identities are hard to implement, and existing calculations treat them at different levels of approximation. Most identify the background with the full metric once the trace has been evaluated. The resulting single-metric flow is not closed: background and fluctuation couplings run differently, and identifying them can alter the fixed-point structure \cite{Litim:2002hj,Bridle:2013sra}. Bimetric truncations \cite{Manrique:2009udq,Manrique:2010new,Becker:2014yil} and the fluctuation approach \cite{Pawlowski:2020vii} keep the two dependences apart and find that the difference can be quantitatively important. The price is a much larger theory space, in which the identities are usually imposed approximately or checked afterwards; they have been solved together with the flow only in simplified settings such as conformally reduced gravity \cite{Dietz:2015owa,Labus:2016lkh}. Recently, a bilocal formulation of flows with field-dependent regulators make explicit which additional terms are needed when regulating only on the background field and their role in recovering universal quantities \cite{Bonanno:2026iuc}.

Even where the background dependence is under control, a second limitation remains, and it is  one we address. The scale $k$ is a label attached to the spectrum of an operator built from the auxiliary geometry. The formalism does not say which physical length, time or curvature an intermediate value of $k$ corresponds to. Applications to cosmology or black holes therefore add a separate rule identifying $k$ with a physical quantity, and different rules lead to different predictions \cite{Bonanno:2020grd}.  Thus the issue is in principle not the consistency of the background-field FRG (assuming that one could account for the split) but the physical interpretation of the coarse-graining scale at finite $k$. Our question is whether this resolution can instead be tied directly to physical geometric observables.

Answering this question means returning to the two ingredients of the regulator identified above, the scale and the operator that orders the modes. Each loses its meaning in gravity for its own reason. For the scale, the problem is the one just described: without a fixed metric, a number with dimensions of inverse length has no invariant meaning, and a value of $k$ specifies a physical resolution only once it is tied to a geometric observable. This concerns intermediate scales only; the endpoints $k\to0$ and $k\to\infty$ do not depend on how the scales in between are labelled.

The ordering operator has the same problem in a different form. A coordinate mode label is not a physical momentum: its wavelength is assigned by the geometry, and the geometry is dynamical. The same mode can therefore have different physical wavelengths on different geometries, and a regulator that orders modes by their labels does not order them by physical size.

The gravitational cutoff must therefore be constructed from physical data in
both entries. One must specify the physical resolution being varied and the
geometric or relational operator whose spectrum orders the fluctuations at that
resolution. This is where a background-independent implementation of the
Wilsonian idea differs from ordinary background-field flows: it extends intrinsic
spectral coarse graining on fixed curved backgrounds by making both the
resolution scale and the spectral operator depend on dynamical geometric data.

A canonical formulation is a natural place to attempt this, because the objects
one needs are already present. There the effective description is organized by a
symplectic form and a Hamiltonian density, and the geometric observables that
could supply a physical resolution (volumes, areas, spectra) are functions
on phase space.

\subsection{Projection onto physical theory space}
\label{subsec:essential}

Once the resolution and the
ordering operator have been discussed, obtaining beta functions from the trace in Eq.~\eqref{eq:wetterich} also requires a projection. In fact, one needs to choose a basis of operators $\mathcal{O}_A$ and a corresponding truncation that selects  coordinates on a theory space $\mathcal{T}$,
\begin{equation}
	\Gamma_k = \sum_A g^A(k)\, \mathcal{O}_A ,
	\label{eq:truncation}
\end{equation}
Here the couplings $g^A (k)$ are running, scale-dependent couplings. Hence, a projection prescription maps the functional right-hand side of
Eq.~\eqref{eq:wetterich} onto the same operator basis. The resulting beta
functions therefore depend on both the trace and the projection. 

A useful projection should retain only changes that correspond to physically distinct theories, rather than changes with no independent physical content. The latter include, for example, variations that can be absorbed into field redefinitions or normalization conventions. This leads to the distinction between essential and redundant directions in theory space \cite{Baldazzi:2021ydj,Baldazzi:2021orb}. The practical problem is therefore to choose a basis of operators, and a corresponding projection, that isolates the physical information carried by the RG flow. In this spirit, an
essential coupling changes at least one physical observable after unphysical redundancies (such as gauge-fixing and
field redefinitions) have been quotiented out. On the other hand, a redundant coupling is a coupling whose running can be absorbed into field redefinitions or normalization conventions.

A wave-function
renormalization coefficient is the easiest example of a quantity whose isolated running is not
invariant: a field rescaling can move its scale dependence into masses and
interactions. In the canonical formulation of Sec.~\ref{sec:theoryspace} the same
logic will apply to the symplectic normalization. Its running is physical only
through the normalization condition and the induced running of the Hamiltonian
couplings, not as an additional independent essential coupling.

Consider a scalar truncation
\begin{equation}
    \Gamma_k[\phi]=\int\!\dif^dx\left[\frac12 Z_k(\partial\phi)^2
    +\frac12 m_k^2\phi^2+\frac{\lambda_k}{4!}\phi^4+\cdots\right].
\end{equation}
If $Z_k>0$, define the renormalized field $\phi_R=Z_k^{1/2}\phi$.  The kinetic term becomes canonical, but the other couplings change,
\begin{equation}
    m_{R,k}^2=\frac{m_k^2}{Z_k},\qquad
    \lambda_{R,k}=\frac{\lambda_k}{Z_k^2}.
\end{equation}
Fixing $Z_k$ defines normalized field coordinates and transfers its running into the remaining couplings. Establishing essential couplings then requires identifying combinations that survive the remaining admissible field redefinitions. The anomalous dimension
\begin{equation}
    \eta=-\partial_{\log k}\log Z_k
\end{equation}
then records how the chosen field normalization has to be readjusted along the flow.

Exactly the same issue appears in canonical variables. The factor $z_k$ multiplying the symplectic term $P\dot Q$ fixes the normalization of the canonical frame. A scale-dependent canonical rescaling can keep this coefficient fixed, but the same rescaling changes the couplings in $H_k$. The running associated with $z_k$ therefore reflects a change of parametrization rather than an independent physical interaction, and must be accounted for when defining the RG flow of the Hamiltonian. This is the canonical counterpart of wave-function renormalization.

The physical theory space $\mathcal{T}_{\rm phys}$ should therefore be thought of schematically as
\begin{equation}
	\mathcal{T}_{\rm phys}
	= \mathcal{T}_{\rm all}\big/
	\{\text{redundant field redefinitions}\}.
	\label{eq:tphys}
\end{equation}
A fixed point relevant for asymptotic safety is a fixed point of the induced RG vector field on this quotient, within the accuracy of the truncation. The calculation below fixes the constant symplectic normalization and selected terms in the derivative expansion. The resulting coefficients are  coordinates on the retained theory space, at fixed normalization. 

The same statement may be phrased as follows. A change of
Darboux frame is not a new physical interaction. This is the analogue of choosing running field coordinates while keeping track of
the corresponding redundant directions. In both languages, the essential
information is the flow of observable deformations after the normalization
convention has been fixed.

With the physical projection problem discussed, the remaining issue is the notion of background-independent scale and ordering of modes. Section~\ref{sec:relational} therefore replaces
the external cutoff by a relational scale-setting rule and mode ordering.

\section{Relational coarse graining in a background-independent theory}
\label{sec:relational}

To formulate a  renormalization group flow for quantum gravity, one first has to specify the physical observables to which the coarse graining is applied. In a diffeomorphism-invariant theory, these observables cannot be tied directly to coordinate points; instead they must be defined relationally, for example with respect to physical clocks, rods, or other reference fields
\cite{Kuchar:1991tyi,Brown:1994ndk,Thiemann:2004ecv,Dittrich:2005wkq,Tambornino:2011mkq,Giesel:2007abb,Giesel:2012hmq,Goeller:2022rsx,Sartini:2026stm}.
Recent work has also formulated gravitational path integrals and effective actions directly in terms of relational observables, with explicit attention to covariance under changes of quantum reference frame \cite{Aguilar-Gutierrez:2026svf}. This provides a complementary starting point for relational renormalization without the need of reduction. Here we address the  problem of defining the physical RG resolution and the spectral ordering of fluctuations from the  geometric data within a reduced phase space framework.

Once this relational localization has been fixed, as discussed, the RG construction requires two additional ingredients: a physical resolution scale and a geometric criterion for ordering fluctuations into long- and short-wavelength modes.
These are the aspects we address in this work.

The coarse-graining prescription must therefore specify two ingredients:
a physical resolution scale \(k_{\rm phys}\) and a geometric operator \(\Delta_{\rm rel}\) whose spectrum orders the fluctuations.
The first tells us {at what physical resolution} an effective description is defined. The second tells us {which modes} are above or below that resolution. These are logically distinct requirements, although consistency will tie them to the same quantum geometry.

\subsection{Physical scale setting}
\label{subsec:loc-vs-res}

A running coupling compares effective descriptions at different resolutions. The scale appearing in that comparison must therefore have a physical meaning. In a background-independent theory this meaning cannot be assigned by referring afterwards to a coordinate cutoff; it must be built directly from the geometric and relational data entering the observable.

A simple example, and the one relevant for the cosmological homogeneous sector studied below, is provided by the physical volume of a relationally selected region \(\mathcal R_\chi\). Let $\chi^I$ denote the set of relational coordinate fields, and let $\mathcal R$ be a region in the corresponding relational-coordinate space. Its image in the spatial manifold defines the physical region $\mathcal R_\chi$, with preimage $\chi^{-1}(\mathcal R)$ in the coordinate chart $X^i$. The observable volume of this region is
\begin{equation}
    V_{\obs}(\mathcal R_\chi)
    =
    \int_{\chi^{-1}(\mathcal R)}
    \dif^d X\,\sqrt{q_\chi(X)} ,
    \label{eq:vobs}
\end{equation}
Here $d$ is the spatial dimension. The metric in relational coordinates is $q_{IJ}^{(\chi)}$. In Eq.~\eqref{eq:vobs}, $q_\chi(X)$ denotes the determinant of its pullback to the integration chart $X$, so that
\begin{equation}
 \sqrt{q_\chi(X)}=
 \left|\det\frac{\partial\chi}{\partial X}\right|
 \sqrt{\det q^{(\chi)}(\chi(X))}.
 \label{eq:volume-pullback}
\end{equation}
Equivalently, the volume is $\int_{\mathcal R}\dif^d\chi\,\sqrt{\det q^{(\chi)}(\chi)}$. We use this pullback convention for densities written in the $X$ chart below.

If two effective descriptions are to be compared at the same dimensionless linear resolution of this region, dimensional analysis fixes the associated inverse length to scale as
\begin{equation}
    k_V
    =
    \xi\,V_{\obs}^{-1/d},
    \qquad
    k_V V_{\obs}^{1/d}
    =
    \xi ,
    \label{eq:physical-scale}
\end{equation}
with \(\xi\) a dimensionless scheme parameter. The second form makes the physical content particularly transparent. The quantity held fixed is not an externally prescribed inverse length but the resolution measured relative to the physical size of the region itself. If the region becomes larger, the inverse length corresponding to the same dimensionless resolution becomes smaller. The scale therefore responds to the geometry rather than being imposed independently of it.

Importantly, the volume is only one possible choice. It is natural when the observable is associated with a compact region or with a homogeneous sector, but other systems may suggest different scale-setting variables. A boundary observable may be organized by a physical area or radius, a two-point function by the proper separation between its arguments, and a spectral observable directly by an eigenvalue of a geometric operator. More generally,
\begin{equation}
    k_{\rm phys}
    =
    k_{\rm phys}[\mathcal G,\chi,\mathcal B],
    \label{eq:physical-scale-functional}
\end{equation}
where \(\mathcal G\) denotes geometric data, \(\chi\) the relational reference system, and \(\mathcal B\) possible boundary or observer data. The choice of \(k_{\rm phys}\) is therefore part of the definition of the coarse-graining scheme, much as a renormalization prescription is part of the definition of a running coupling in ordinary field theory. Different choices need not define the same scheme, and comparisons between flows require the scale-setting prescriptions to be compared as well.

For the applications below, two cases are worth distinguishing. If the relational conditions select a compact spatial manifold, such as a homogeneous three-torus, \(V_{\obs}\) may simply be its total physical volume and no boundary conditions are required. If instead one studies a finite subregion, its boundary geometry and boundary conditions become part of the physical setup. In either case, \(k_{\rm phys}\) labels a family of effective descriptions.

The scale alone, however, is not sufficient. One must still specify which fluctuations are regarded as long- or short-wavelength relative to it.

\subsection{Mode ordering and the relational cutoff pair}
\label{subsec:pair}

A regulator acts mode by mode and therefore requires an operator whose spectrum orders the fluctuations. In a background-independent setting, this ordering should be defined relationally from the dynamical geometry itself.
The complete relational cutoff data are consequently given by the pair
\begin{equation}
    \mathcal C_{\rm rel}
    =
    \left(
        k_{\rm phys},
        \Delta_{\rm rel}
    \right),
    \label{eq:relational-cutoff-pair}
\end{equation}
where \(k_{\rm phys}\) specifies the physical resolution and \(\Delta_{\rm rel}\) supplies the spectral ordering. In a general inhomogeneous theory, the relational spectral operator may be constructed from the physical spatial geometry, for example through a Laplace-type operator expressed in relational coordinates. Its eigenvalues would then order spatial fluctuations relative to the geometric scale \(k_{\mathrm{phys}}\). 

For a uniform rescaling of a fixed reference geometry, a mode with reference eigenvalue $\nu_n$ acquires its physical eigenvalue through a common geometric factor,
\begin{equation}
    \lambda_n^{\rm phys}
    =
    \mathfrak J[\mathcal G]\,\nu_n ,
    \label{eq:geometric-conversion}
\end{equation}
where $\mathfrak J[\mathcal G]$ is the inverse squared length of that rescaling. For a general changing shape, each eigenvalue has its own geometric dependence $\lambda_n[\mathcal G]$.

For the isotropic, fixed-shape three-dimensional sector used below,
\begin{equation}
    \lambda_{\vec n}^{\rm phys}
    =
    v_0^{-2/3}\nu_{\vec n},
\end{equation}
which is simply the statement that a coordinate wavenumber acquires a physical meaning only after it is measured relative to the physical size of the cell. In cosmological language, this is the usual distinction between comoving and physical scales: a comoving wavenumber becomes a physical wavenumber only after the geometry, through the physical size of the cell, is taken into account.

The regulator must therefore suppress fluctuations according to \(\lambda_n^{\rm phys}\), not according to the coordinate label \(\nu_n\). Its spectral dependence can only enter through a dimensionless physical ratio,
\begin{equation}
    R_{k_{\rm phys}}
    =
    R\!\left[
        k_{\rm phys}[\mathcal G,\chi,\mathcal B],
        \Delta_{\rm rel}[\mathcal G,\chi,\mathcal B]
    \right]
    =
    R\!\left(
        \frac{\mathfrak J[\mathcal G]\,\nu_n}
             {k_{\rm phys}^{2}}
    \right).
    \label{eq:relational-regulator}
\end{equation}

The geometry thus enters in two places. It determines the physical eigenvalue through \(\Delta_{\rm rel}\), and it determines the scale against which that eigenvalue is compared through \(k_{\rm phys}\). These two appearances are not independent.

For the volume-based prescription, we choose $k_{\rm phys}^2\propto\mathfrak J[\mathcal G]$. This is a scale-matching choice for a specified region and shape. With $k=\xi v_0^{-1/3}$ and $\lambda_n^{\rm phys}=v_0^{-2/3}\nu_n$, it implies
\begin{equation}
 \frac{\lambda_n^{\rm phys}}{k^2}=\frac{\nu_n}{\xi^2}.
 \label{eq:fixed-spatial-labels}
\end{equation}
Uniform volume rescaling at fixed $\xi$ therefore does not move spatial spectral labels across this cutoff. The homogeneous calculation below integrates dust-time frequency modes. Relating that trace to a spatial mode-elimination map requires an extension beyond homogeneity.

The relational construction retains scheme dependence through the regulator shape, the dimensionless resolution $\xi$ and the truncation. Their influence must be tested within the specified projection. The geometric scale-setting rule supplies the physical interpretation of the resolution used in that comparison.

\bigskip

The ingredients required to define the flow can now be stated compactly. Our proposed coarse-graining scheme consists of
\begin{itemize}
    \item the relational observables whose effective dynamics is being studied;
    \item a physical resolution \(k_{\rm phys}\);
    \item a relational spectral operator \(\Delta_{\rm rel}\);
    \item a fixed projection onto coordinates  along the essential directions in theory space.
\end{itemize}

\subsection{Volume resolution and the Hamiltonian density argument}
\label{subsec:volume-hamiltonian}

The local Hamiltonian density and the geometric resolution rule enter the homogeneous calculation together. Their volume dependence can be tracked by first specifying the relational region and the fixed dimensionless resolution $k_VV_{\obs}^{1/d}=\xi$. We show here that this volume dependence is more general than the homogeneous case.

The gravitational Hamiltonian is obtained by integrating a local density over the chosen spatial region $\mathcal R$,
\begin{equation}
    \int_{\mathcal R}
    \dif^d X\,\sqrt{q_\chi}\,\mathcal H ,
\end{equation}
where $q_\chi$ is the determinant of the spatial metric and $\mathcal H$ is the Hamiltonian density per unit physical volume. The same measure defines the physical volume,
\begin{equation}
    V_{\obs}
    =
    \int_{\mathcal R}
    \dif^d X\,\sqrt{q_\chi}.
\end{equation}
Thus the volume dependence entering the reduced Hamiltonian is inherited directly from the spatial measure, rather than being a peculiarity of the homogeneous parametrization.
This is a statement about the canonical formulation of general relativity, and it
holds before any truncation is chosen. The two factors play different roles. The
measure $\sqrt{q_\chi}\,\dif^dX$ is {extensive}: it grows with the size of
the relational region. The density $\mathcal H$ is {intensive}: it carries
the local couplings and does not know how large the region is. The volume
therefore belongs to the normalization of the generator, while the couplings live
in $\mathcal H$.

Using volume as the sole geometric length datum and fixing $\xi$ gives the inverse length $k_V=\xi V_{\obs}^{-1/d}$. This is a finite-region resolution prescription. Hamiltonian extensivity describes adding regions, whereas the inverse-length scaling describes a uniform change of geometric size at fixed shape. An additional physical length would allow further dimensionless dependence in the resolution rule.

The same argument can be stated locally. Consider a fixed cell in relational coordinates with coordinate volume $\delta^dX$. Its physical volume is
\begin{equation}
    \delta V_{\rm phys}(X)
    =
    \sqrt{q_\chi(X)}\,\delta^dX .
\end{equation}
The corresponding physical linear size and inverse-length resolution scale are therefore
\begin{equation}
    \ell_{\rm phys}(X)
    \sim
    [\delta V_{\rm phys}(X)]^{1/d},
    \qquad
    k_{\rm phys}(X)
    \sim
    [\delta V_{\rm phys}(X)]^{-1/d}.
\end{equation}
For a fixed relational coordinate cell, this gives
\begin{equation}
    k_{\rm phys}(X)
    \propto
    q_\chi(X)^{-1/(2d)} .
\end{equation}
The finite-region relation $k_{\rm phys}\propto V_{\rm obs}^{-1/d}$ is the corresponding integrated version.

The volume scaling must also be consistent with the spectral ordering used in the regulator, as discussed in the previous Section. Consider a uniform rescaling of the relational spatial metric,
\begin{equation}
    q_{\chi,ab}\longrightarrow \zeta^2 q_{\chi,ab}.
\end{equation}
Physical lengths then scale as $\zeta$, and hence
\begin{equation}
    V_{\rm obs}\longrightarrow \zeta^d V_{\rm obs},
    \qquad
    k_V\longrightarrow \zeta^{-1}k_V .
\end{equation}
At the same time, the eigenvalues of a second-order geometric operator scale as
\begin{equation}
    \lambda_n^{\rm phys}
    \longrightarrow
    \zeta^{-2}\lambda_n^{\rm phys}.
\end{equation}
It follows that the dimensionless spectral variable entering the regulator,
\begin{equation}
    \frac{\lambda_n^{\rm phys}}{k_V^2},
\end{equation}
is invariant. Thus the physical resolution and the spectral ordering transform with the same geometry, as required for a consistent cutoff prescription.

\begin{figure}[t]
 \centering
\begin{tikzpicture}[>={Stealth[length=5pt,width=4pt]},
  wl/.style={line width=0.45pt,black!70}]
 \newcommand{\stack}[3]{%
  \begin{scope}[shift={(#1,0)}]
   \pgfmathsetmacro{\side}{#2}
   \pgfmathsetmacro{\cellw}{#2/#3}
   \pgfmathtruncatemacro{\nm}{#3-1}
   \foreach \i in {0,...,\nm}{\foreach \j in {0,...,\nm}{
     \pgfmathsetmacro{\px}{(\i+0.5)*\cellw+0.5*(\j+0.5)*\cellw}
     \pgfmathsetmacro{\py}{0.35*(\j+0.5)*\cellw}
     \draw[wl] (\px,\py-0.55)--(\px,\py);
   }}
   \foreach \h in {0,1.5,3.0}{
    \begin{scope}[shift={(0,\h)},cm={1,0,0.5,0.35,(0,0)}]
     \fill[black!6] (0,0) rectangle (\side,\side);
     \foreach \i in {1,...,\nm}{
      \draw[black!45,line width=0.3pt] (\i*\cellw,0)--(\i*\cellw,\side);
      \draw[black!45,line width=0.3pt] (0,\i*\cellw)--(\side,\i*\cellw);
     }
     \foreach \i in {0,...,\nm}{\foreach \j in {0,...,\nm}{
      \fill ({(\i+0.5)*\cellw},{(\j+0.5)*\cellw}) circle[radius=0.085*\cellw];
     }}
     \draw[line width=0.8pt] (0,0) rectangle (\side,\side);
    \end{scope}
    \pgfmathsetmacro{\len}{\h<2.9 ? 1.5 : 0.55}
    \foreach \i in {0,...,\nm}{\foreach \j in {0,...,\nm}{
      \pgfmathsetmacro{\px}{(\i+0.5)*\cellw+0.5*(\j+0.5)*\cellw}
      \pgfmathsetmacro{\py}{0.35*(\j+0.5)*\cellw}
      \draw[wl] (\px,\py+\h)--(\px,\py+\h+\len);
    }}
   }
  \end{scope}}
 \stack{0}{1.6}{2}
 \stack{4.3}{2.8}{2}
 \draw[->,line width=0.5pt] (-0.7,-0.4)--(-0.7,3.9)
   node[above,font=\small] {dust time $T$};
 \draw[->,line width=0.5pt] (2.75,1.85)--(4.05,1.85)
   node[midway,above=1pt,font=\small] {$k$ decreases};
 \node[font=\small] at (3.4,1.55) {$\widetilde v$ fixed};
 \node[font=\small] at (1.2,-0.95) {scale $k$};
 \node[font=\small] at (6.4,-0.95) {scale $k'<k$};
\end{tikzpicture}
 \caption{Each slice is a surface of constant dust time
 $T$; the region of volume $v_0$ is divided into $\widetilde v=k^3v_0$ cells,
 in the same way on every slice. Lowering the scale from $k$ to $k'<k$ (left
 to right) enlarges the region and the cells together, at a fixed number of
 cells. Fluctuations are ordered by their frequency conjugate to $T$ (vertical
 direction). }
 \label{fig:relational-cutoff}
\end{figure}
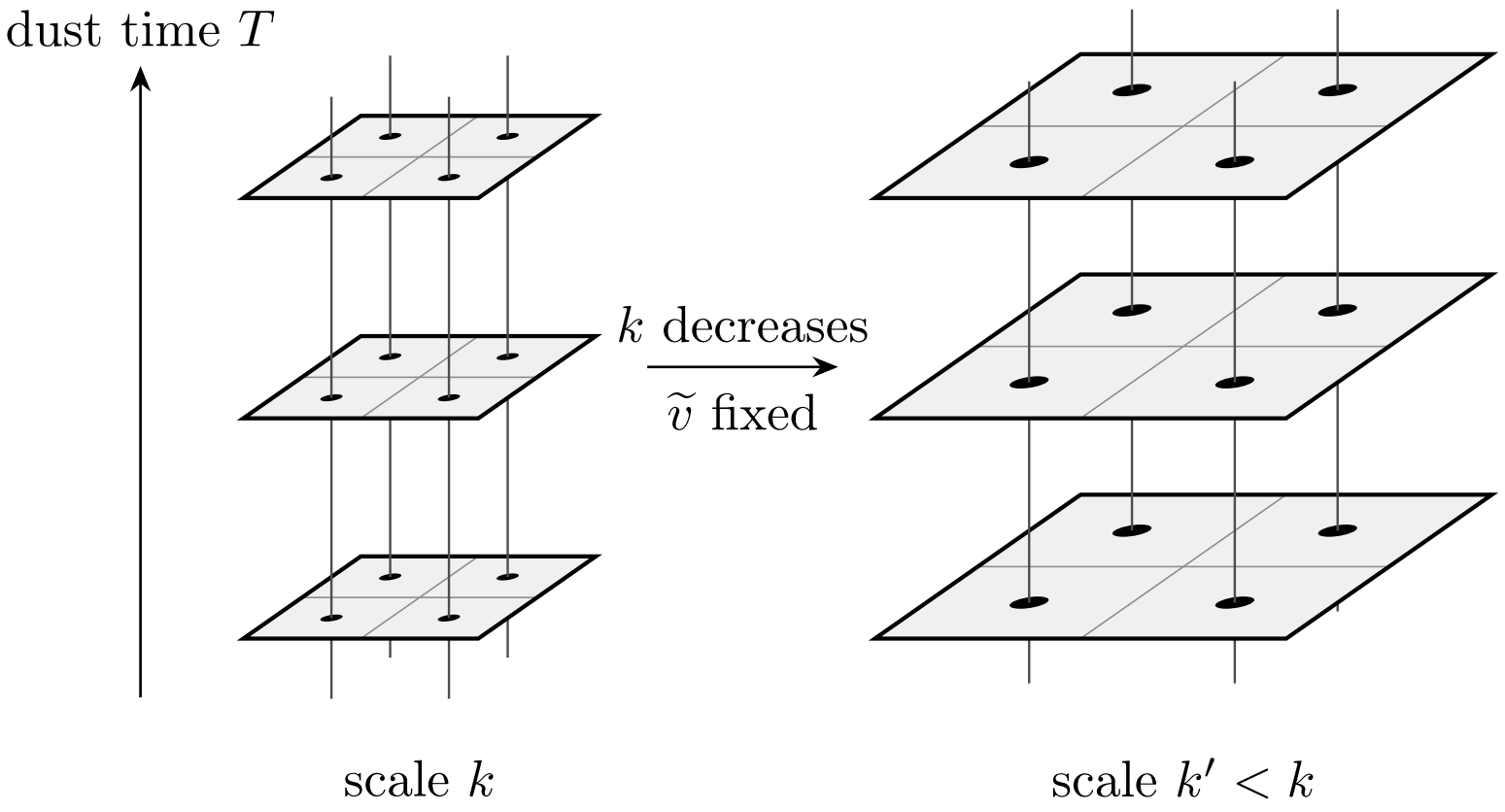

\bigskip
The homogeneous compact sector is the case of constant volume density. Writing
$V_{\obs}(\mathcal R_\chi)=C_{\mathcal R}\,v_0$, with $C_{\mathcal R}$ fixed by
the normalization of the fiducial cell, the compact coordinate volume, or the
number of copies of the fiducial cell, Eq.~\eqref{eq:physical-scale} becomes
\begin{equation}
	k_V=\xi\,C_{\mathcal R}^{-1/d}\,v_0^{-1/d}.
\end{equation}
The constant $C_{\mathcal R}^{-1/d}$ carries no running information and is
absorbed into the scheme parameter, leaving
\begin{equation}
	k_{\mathrm{phys}}=\xi_{\mathcal R}\,v_0^{-1/d},
	\qquad
\widetilde v := k_{\mathrm{phys}}^{\,d}\,v_0 = \xi_{\mathcal R}^{\,d} .
	\label{eq:homogeneous-volume-resolution}
\end{equation}
Thus $\widetilde v$ counts the cells of linear size $1/k_{\rm phys}$ contained in the region, up to a convention-dependent factor. It is kept fixed along the flow (Fig.~\ref{fig:relational-cutoff}) and is distinct from the dynamical physical volume $v$.

That the reduced homogeneous model of Sec.~\ref{sec:scope} realizes the general
argument can be read off from its action, which we quote here in anticipation. Let $v$ denote the homogeneous physical volume and $b$ its conjugate canonical variable, proportional to the homogeneous extrinsic curvature. The reduced action in dust time $T$ is then
\begin{equation}
S
=
\int \dif T\,
\left[
b\,\frac{\dif v}{\dif T}
-\frac{2}{3}\,v\,h_k(b^2,R_1)
\right].
	\label{eq:homogeneous-density-action}
\end{equation}
Here $R_1:=\mathcal E v^{-2/3}$ denotes the homogeneous spatial intrinsic curvature, with $\mathcal E$ a fixed parameter characterizing the intrinsic curvature of the spatial slice. 
The factor $v$ is the homogeneous counterpart of the spatial volume element, while $ h_k$ contains the local dynamical couplings. The reduced action therefore retains the same separation between the extensive volume and the intensive Hamiltonian density. This is the origin of the volume scaling used to define the physical resolution,
$k_V\propto v_0^{-1/d}$.

One important caveat concerns refinement. Under a regrouping of copies of the fiducial cell,
$V_{\obs}\to N_{\mathcal R}V_{\obs}$, the extensive volume changes. But the
physical resolution is defined only after the relational region has been chosen,
so changing the number of copies changes the scheme normalization of the
finite-region problem rather than the density argument. The invariant statement
is the second form of Eq.~\eqref{eq:physical-scale}: one compares effective
descriptions at fixed dimensionless physical resolution of the chosen
region.

\bigskip
In approaches with fundamentally discrete geometry, it is furthermore important to distinguish the existence of a smallest geometric scale from the RG notion of a coarse-graining scale: the former is a property of the underlying quantum geometry, while the latter labels the resolution at which effective degrees of freedom are described. Before turning to the canonical formulation, we clarify this distinction in order to connect the present notion of physical resolution with the geometric scales used in existing discrete and LQG models.

\subsection{Discrete geometry and coarse-graining scale}
\label{subsec:discrete-geometry}

In a theory with discrete quantum geometry, the microscopic geometric scale should be distinguished from the coarse-graining scale. In LQG, geometric spectra introduce characteristic quantum-geometric scales, such as the area gap \cite{Rovelli:1994ge,Ashtekar:1996eg,Ashtekar:2004mmf}. These scales characterize the underlying quantum geometry. By contrast, $k_{\rm phys}^{-1}$ denotes the physical resolution at which an effective description is constructed and need not coincide with the microscopic discreteness scale.

This distinction is important because coarse graining does not ask how small an elementary geometric excitation can be, but how the effective description changes when microscopic degrees of freedom are viewed at a larger physical scale. A discrete theory may therefore admit many effective resolutions above its microscopic scale. Similar distinctions arise in lattice and dynamical-triangulation approaches, where the elementary building blocks define the microscopic regularization while coarse graining and refinement determine how continuum physics is approached \cite{Ambjorn:1998xu,Ambjorn:2005qt,Ambjorn:2024qpb, Ferrero:2025efd}.

The same idea appears in coarse-graining and refinement studies of LQG and spin foams, where microscopic quantum-geometric data are reorganized into effective degrees of freedom at larger scales \cite{Dittrich:2013div,Dittrich:2011ers,Steinhaus:2020gse,Asante:2022wqm,Lang:2017dym,Thiemann:2020nmh}, including a recent search for an ultraviolet fixed point of spin-foam amplitudes \cite{Han:2026hyq}. In loop quantum cosmology, the area gap likewise provides a microscopic quantum-geometric scale, while the effective dynamics refers to geometries whose physical volume can be much larger \cite{Ashtekar:2006iod,Ashtekar:2011kvf}. The role of the area gap is therefore distinct from the role played here by $k_{\rm phys}$.

In the present construction the two notions remain separate. The microscopic quantum geometry constrains the underlying geometric degrees of freedom, whereas $k_{\rm phys}$ specifies the resolution at which they are described effectively. In the homogeneous model this resolution is tied to the physical volume through $k_{\rm phys}\propto V_{\rm obs}^{-1/3}$.

\bigskip

The construction above supplies the scale-setting rule used in the rest of the
paper. In the homogeneous sector the physical volume fixes the RG resolution,
while the fluctuation operator is built from the running canonical Hessian. The
mode content is reduced to a frequency trace, but the scale remains spatial and
gravity supplies its canonical dimensions. Appendix~\ref{app:flow-trace} gives the fluctuation operator in the original cosmological variables $(b,v)$.  
We now turn to the canonical theory space on which the flow defined by our cutoff pair acts.

\section{Canonical theory space}
\label{sec:theoryspace}

The canonical parametrization is useful here for a physical reason: the momentum
dependence of the Hamiltonian directly determines the relation between canonical
momentum and physical velocity. A flow of the scale-dependent Hamiltonian $H_k$ can therefore change not only a
kinetic normalization but the shape of the kinetic law itself. The exact
Legendre transform makes this statement precise and provides the bridge to the
Lagrangian language used in most FRG calculations.

 When the momentum-velocity relation is invertible, the Hamiltonian and Lagrangian descriptions contain the same kinetic information. In particular, the momentum dependence of the Hamiltonian determines the kinetic response in the Lagrangian description. A Hamiltonian quadratic in momentum reproduces the familiar  local potential approximation with wave-function renormalization, usually denoted LPA$'$, form, while higher powers of momentum describe nonlinear dependence on the first time derivative.
A separate issue concerns the normalization of the canonical variables. This normalization is redundant, but its scale dependence must be taken into account when extracting the physical RG flow. Appendix~\ref{app:hamiltonian-lagrangian} gives the canonical--Lagrangian correspondence, and Appendix~\ref{app:projection-source} derives the flow in the running normalization.

\subsection{The ansatz and its exact Lagrangian image}
\label{subsec:ansatz-legendre-schur}
\label{subsec:ansatz}
\label{subsec:legendre}
\label{subsec:schur}

We now specialize to the homogeneous sector used in the rest of the paper. There are no spatially varying modes in this truncation: the effective dynamics depends only on time, and the fluctuation operator therefore carries a single frequency label. Accordingly, the functional trace encountered below is a one-dimensional frequency integral. This point is conceptually important because the role usually played by a spatial momentum scale is taken over here by the relationally defined physical scale introduced in Sec.~\ref{sec:relational}. In this section $(P,Q)$ stands for a generic canonical pair. In the cosmological model of Sec.~\ref{sec:scope} the fields of the calculation are $(b,v)$, and $(P,Q)$ will denote a convenient reparametrization of them.

As the starting point, let us consider a scale-dependent effective action constructed from the Hamiltonian \(H_k\) and the symplectic term
\begin{equation}
	\Gamma_{H,k}[P,Q]
	=\int\dif T\,\left[z_k\,P\dot Q-H_k(P,Q)\right],
	\qquad z_k\neq0 .
	\label{eq:H-action}
\end{equation}
Here a dot denotes a derivative with respect to physical dust time $T$. RG time is denoted by $t=\log k$. 
More generally, the local one-form may be field dependent,
\begin{equation}
	\Gamma_{H,k}[\Phi]
	=\int\dif T\,\left[\Theta_{k,a}(\Phi)\dot\Phi^a-H_k(\Phi)\right],
	\qquad
	\Omega_k:=\dif\Theta_k=z_k(P,Q)\,\dif P\wedge\dif Q .
	\label{eq:general-first-order}
\end{equation}
where \(\Phi^a=(Q,P)\) denotes the canonical phase-space variables. The one-form $\Theta_k=\Theta_{k,a}\,\dif\Phi^a$ is the symplectic potential, and $\Omega_k$ is its exterior derivative on phase space, the symplectic two-form. The function $z_k(P,Q)$ is the symplectic density; $\Omega_k$ is nondegenerate where it does not vanish. Equation~\eqref{eq:H-action} is the special case $\Theta_k=z_kP\,\dif Q$ with constant $z_k$.
In the functional RG literature, the local potential approximation  retains a running potential but no nontrivial derivative interactions. Its derivative-improved version, commonly denoted LPA$'$, also keeps a running wave-function factor \(Z_k\); allowing \(Z_k\) to depend on the field gives the natural next refinement of this approximation. For orientation, the Lagrangian counterpart familiar from LPA$'$ is
\begin{equation}
	\Gamma_{L,k}[Q]
	=
	\int\dif\tau\left[
		V_k(Q)
	+\tfrac12 Z_k(Q)(\partial_\tau Q)^2
	\right] .
	\label{eq:LPA-prime}
\end{equation}
With that fixed, the correspondence between the two parametrizations is not the
obvious one. Equation~\eqref{eq:LPA-prime} has two functions, $V_k$ and $Z_k$.
Equation~\eqref{eq:H-action} has two functions as well, $H_k$ and $z_k$. The Hamiltonian $H_k(P,Q)$ carries both the
potential and the kinetic information, while $z_k$ carries only the normalization
of the canonical frame. We make this dictionary   precise in
Sec.~\ref{subsec:inside-and-beyond}.

It is important to emphasize where Eq.~\eqref{eq:H-action} comes from. It is a physical
Hamiltonian, generating evolution in the reading of a material clock, so no
constraint remains to be imposed alongside it. That is a property of a fully
deparametrized system. It is also the reason the canonical chart is the natural setting for the
relational scale-setting of Sec.~\ref{sec:relational}, since volumes, areas and
spectra are functions on this phase space rather than background data.

Our theory space consists of local first-order actions of the form \eqref{eq:general-first-order} with a nondegenerate symplectic form. Higher powers of the momentum in $H_k$ change the relation between momentum and velocity but add no higher time derivatives. Terms that the flow generates outside this space are treated in Sec.~\ref{subsec:kinetic-normalization}.

Two structural facts about \eqref{eq:general-first-order} will be used. First, whenever the symplectic density is nonvanishing, one can introduce a local Darboux momentum \(P_D\) such that
\[
\Omega_k=\dif P_D\wedge\dif Q,
\]
so that \(z_k\) is normalized to unity at a chosen RG scale. In the field-theoretic setting we work with an ultralocal, pointwise nondegenerate symplectic density, for which this Darboux normalization can be implemented independently at each spatial point. This running choice of canonical frame underlies the normalization condition used below. Second, since the trace generates an antisymmetric, odd-frequency
piece of the two-point function, 
the normalization of the canonical frame runs. The Darboux normalization must therefore
be performed  at each scale, and what survives is a connection rather than
a fixed choice of variables. This is the content of
Sec.~\ref{subsec:kinetic-normalization}, and it is the canonical analogue of a running field
normalization.

Once the Darboux frame has been introduced, it is useful first to state the Legendre map in a general field-independent canonical frame. Let $(Q,P)$ denote the canonical variables and let $z_k$ be the coefficient of the symplectic term. Setting $u=\dot Q$, the momentum equation is
\begin{equation}
	z_k u=\frac{\partial H_k}{\partial P}(P,Q).
	\label{eq:momentum-equation}
\end{equation}
The local Legendre map is invertible whenever
\begin{equation}
\frac{\partial^2 H_k}{\partial P^2}\neq0.
\label{eq:regular-domain}
\end{equation}
On this domain, $P$ can be solved locally as a function $P_k(Q,u)$, and the corresponding Lagrangian is
\begin{equation}
	L_k(Q,u)=z_k P_k(Q,u)\,u
	-H_k\!\left(P_k(Q,u),Q\right).
	\label{eq:legendre-transform}
\end{equation}

For compactness, we denote
\begin{equation}
H_P:=\frac{\partial H_k}{\partial P},
\qquad
H_Q:=\frac{\partial H_k}{\partial Q},
\qquad
H_{PP}:=\frac{\partial^2 H_k}{\partial P^2},
\qquad
H_{PQ}:=\frac{\partial^2 H_k}{\partial P\,\partial Q},
\qquad
H_{QQ}:=\frac{\partial^2 H_k}{\partial Q^2}.
\end{equation}
Differentiating the Legendre transform then gives
\begin{equation}
	L_{uu}=\frac{z_k^2}{H_{PP}},
	\qquad
	L_{Qu}=-\frac{z_k H_{PQ}}{H_{PP}},
	\qquad
	L_{QQ}=-H_{QQ}+\frac{H_{PQ}^2}{H_{PP}}.
	\label{eq:legendre-hessian}
\end{equation}
These are pointwise identities whenever $H_{PP}\neq0$, so that the momentum--velocity relation can be locally inverted.

The same structure extends to several canonical pairs $(Q^i,P_i)$. In that case, $H_{PP}$ is replaced by the momentum--momentum Hessian
\begin{equation}
(H_{PP})_{ij}
:=
\frac{\partial^2 H}{\partial P_i\,\partial P_j}.
\end{equation}
The pointwise construction requires the Hamiltonian to be algebraic in the momenta at each spacetime point. The Gaussian dust deparametrization used below has this property.

We now specialize to the Darboux-normalized frame, denoted by a superscript $D$. In this frame the symplectic coefficient is $z_k=1$, with momentum $P_D$ and Hamiltonian $H_k^D$. The first identity in Eq.~\eqref{eq:legendre-hessian} therefore becomes
\begin{equation}
	L_{uu}
	=
	\frac{1}{H^D_{P_DP_D}},
	\qquad
	H^D_{P_DP_D}
	:=
	\frac{\partial^2 H_k^D}{\partial P_D^2}.
	\label{eq:darboux-residue}
\end{equation}
The boundary $H^D_{P_DP_D}=0$ will become relevant in Sec.~\ref{sec:scope}, where one of the fixed-point branches lies precisely at the loss of local invertibility.

This relation is the key reason why the canonical parametrization is convenient. In the Lagrangian description, \(L_{uu}\) is the wave-function factor whose running would usually be encoded in \(Z_k\). In the Hamiltonian description it is not an independent coupling: it is determined directly by  the quadratic momentum dependence of the Hamiltonian  $H_{PP}$. Once \(H_k\) is specified, the corresponding Lagrangian wave-function renormalization is fixed.

The same relation also makes the difference between the two parametrizations physically meaningful. The canonical description remains regular as long as the symplectic form is nondegenerate, whereas the Lagrangian wave-function factor
\[
	L_{uu}=\frac{z_k^2}{H_{PP}}
\]
diverges when \(H_{PP}\to0\). Thus a locus with vanishing quadratic momentum dependence of the Hamiltonian  can be regular in Hamiltonian variables while appearing singular in Lagrangian variables. This distinction becomes important in Sec.~\ref{sec:scope}, where one fixed-point branch lies precisely on \(H_{PP}=0\).

\bigskip

We can now compute the two-point operator. To make contact with the usual frequency-space FRG analysis \cite{Berges:2000wgy}, we first evaluate it on a time-independent background. The coefficients of the Hessian are then constant and the quadratic kernel $K_H$ governing the fluctuations of the Hamiltonian diagonalizes in frequency space:
\begin{equation}
	K_H(\nu)=
	\begin{pmatrix}
		H_{PP} & H_{PQ}-z_k\nu\\
		H_{PQ}+z_k\nu & H_{QQ}
	\end{pmatrix},
	\label{eq:canonical-hessian}
\end{equation}
which is a \(2\times2\) operator in the \((P,Q)\) fluctuations. Here $\nu$ denotes $\partial_T$ acting to the right; on a Fourier mode $e^{\ii\omega T}$ one has $\nu\to\ii\omega$. With this convention $K_H$ is the Hessian of $H_k-z_kP\dot Q$, and hence the negative of the Hessian of $\Gamma_{H,k}$. To compare with the usual Lagrangian two-point function, which involves only the configuration fluctuation $Q$, we eliminate $P$ at quadratic order. Algebraically, this reduction is given by the Schur complement of the momentum block. Eliminating the momentum fluctuation at quadratic order gives the reduced configuration-space kernel
\begin{equation}
		K_Q
:=\Schur_Q K_H
		=
		H_{QQ}
		-\frac{H_{PQ}^2}{H_{PP}}
		+\frac{z_k^2}{H_{PP}}\,\nu^2.
	\label{eq:schur-response}
\end{equation}
The frequency-independent part is $H_{QQ}-H_{PQ}^2/H_{PP}=-L_{QQ}$, while the coefficient of $\nu^2$ is $L_{uu}$. This becomes, on a time-independent background,
\begin{equation}
K_Q
=
-L_{QQ}
+L_{uu}\partial_T^2.
\end{equation}

The quadratic kernel obtained directly from the Lagrangian will be denoted by
\begin{equation}
K_L
:=
L_{QQ}
-L_{uu}\partial_T^2 .
\end{equation}
Hence
\begin{equation}
K_Q=-K_L.
\end{equation}
The overall sign reflects the convention relating the Hamiltonian and Lagrangian Hessians.

For a time-dependent background, the coefficients no longer commute with ${\partial_T}$, so the reduction of the canonical kernel must preserve the operator ordering. We therefore define
\begin{equation}
	K_Q
	:=
	K_{QQ}
	-
	K_{QP}K_{PP}^{-1}K_{PQ}.
	\label{eq:ordered-schur}
\end{equation}

The quadratic kernel obtained directly from a general local Lagrangian $L(Q,u)$, with $u=\dot Q$, is
\begin{equation}
	K_L
	:=
	-{\partial_T} L_{uu}{\partial_T}
	+L_{QQ}
	-{\partial_T} L_{Qu}.
	\label{eq:general-L-hessian}
\end{equation}
Using the Legendre relations, the ordered canonical reduction reproduces the same configuration-space response up to the overall Hamiltonian--Lagrangian sign convention,
	$K_Q=-K_L$.
In particular, the derivatives act on the background-dependent factors $H_{PP}^{-1}$ and $H_{PQ}/H_{PP}$, as shown explicitly in Appendix~\ref{app:hamiltonian-lagrangian}.

Equations~\eqref{eq:legendre-hessian} and \eqref{eq:ordered-schur} provide the map between the Lagrangian and canonical formulations used throughout the paper. The identity itself is not restricted to one dimension. What is special to the single-pair reduction is that the coefficient of \(\nu^2\) can be identified directly with a single wave-function residue. With several canonical pairs the Schur complement becomes a matrix operator, and extracting a wave-function factor requires the corresponding tensor decomposition and gauge fixing.

\bigskip
A remark on the role of $K_Q$ is in order at this stage. The Schur complement gives the two-point operator for $Q$ that is encoded in the canonical theory, and we use it to compare with the Lagrangian formulation. It is not the operator that enters the flow. The regulated trace is taken over the full first-order operator on phase space, because eliminating the momentum and introducing the regulator do not commute: $K_Q$ keeps the response of $Q$ but not the full spectrum of the canonical Hessian. For a quadratic Hamiltonian the momentum can be integrated out explicitly, and Appendix~\ref{app:hamiltonian-lagrangian} shows that a cutoff on the momentum then enters both the kinetic term and the measure for $Q$.

The variables differ as well. In the cosmological model the sources couple to the original variables $(b,v)$, with the fluctuations normalized as in Eq.~\eqref{eq:bv-rescale-app}; the pair $(P,Q)$ serves here only to describe the Legendre transform. Section~\ref{sec:cosmo-setup-main} gives the corresponding transformation of the sources and the Hessian.

\subsection{\texorpdfstring{LPA$'$}{LPA'}}
\label{subsec:inside-and-beyond}

To make the relation with the familiar LPA$'$ parametrization explicit, it is useful to first consider the simplest regular Hamiltonian for which the momentum can be eliminated exactly. We therefore  specialize to a Hamiltonian quadratic in \(P\),
\begin{equation}
	H_k(P,Q)=V_k(Q)+\tfrac12 A_k(Q)P^2 .
	\label{eq:quadratic-H}
\end{equation}
In this sector the momentum--velocity relation is linear, so the Legendre transform can be performed in closed form and the relation between the Hamiltonian curvature \(H_{PP}=A_k(Q)\) and the Lagrangian wave-function renormalization becomes  transparent:
\begin{equation}
L_k(Q,u)=-V_k(Q)+\tfrac12 Z_k(Q)u^2,
		\qquad Z_k=\frac{z_k^2}{A_k}
	\label{eq:quadratic-LPA-map}
\end{equation}
This is the Lorentzian Legendre image, with $u=\dif Q/\dif T$. Under $T=-\ii\tau$ and $S_E=-\ii S_L|_{T=-\ii\tau}$, it gives the Euclidean expression in Eq.~\eqref{eq:LPA-prime}.

The LPA$'$ form is thus the sector of the canonical theory space that is quadratic in the momentum. This is a statement about the local action. It does not mean that the canonical flow reproduces a Lagrangian LPA$'$ flow with an independently chosen regulator and sources. When the momentum is integrated out in the presence of a cutoff, the cutoff reappears in the kinetic term and in the measure for $Q$ (Appendix~\ref{app:hamiltonian-lagrangian}); the two formulations agree only if the Lagrangian one uses this induced cutoff and measure.

\bigskip
As the next step, before discussing the general truncation, consider the Hamiltonian
\begin{equation}
    H(P)=\frac{A}{2}P^2+\frac{A_4}{4}P^4.
\end{equation}
Hamilton's equation gives
\begin{equation}
    u\equiv\dot Q=AP+A_4P^3.
\end{equation}
For $A_4=0$ this is the familiar linear relation between momentum and velocity. Turning on $A_4$ simply bends the curve $u(P)$.  Near $u=0$, solving perturbatively for $P(u)$ and Legendre transforming gives
\begin{equation}
    L(u)=\frac{u^2}{2A}-\frac{A_4}{4A^4}u^4+O(u^6).
\end{equation}
This is the basic mechanism behind the kinetic truncation used below. While the quadratic momentum sector reproduces the LPA$'$ form, higher powers of \(P\) generate nonlinear dependence on the first time derivative,
\begin{equation}
	L(Q,u)=-V(Q)+\tfrac12 Z(Q)u^2
	+\tfrac14Z_4(Q)u^4+O(u^6).
	\label{eq:quartic-velocity}
\end{equation}
where $Z(Q)$ is the quadratic kinetic coefficient and $Z_4(Q)$ denotes the quartic kinetic coupling, i.e. the leading nonlinear correction in the velocity $u=\dot Q$.
Within the retained first-order sector, the RG can therefore modify the kinetic law without introducing higher time derivatives or additional propagating degrees of freedom.
This is the canonical counterpart of a kinetic-function truncation
$\Gamma_k\simeq\int f_k(X)$ of the kind studied for shift-symmetric scalars and
gauge fields \cite{Laporte:2022gft}. The absence of higher time derivatives is a structural
feature  so the Ostrogradsky problem that affects
covariant higher-derivative truncations is avoided.

The effect of the quartic kinetic term can be seen directly from the two-point operator. It does not generate a new \(\nu^4\) contribution. Instead, it changes the coefficient of the existing \(\nu^2\) term,
\begin{equation}
	L_{uu}=Z+3Z_4u^2+O(u^4).
	\label{eq:residue-velocity-jet}
\end{equation}
Thus \(Z_4\) appears as a velocity dependence of the wave-function residue. A projector evaluated at \(u=0\), as in the usual LPA$'$ extraction of \(Z\), is therefore insensitive to \(Z_4\). Its value can be read from the $u^2$ coefficient of $L_{uu}$ at the origin.

The statement concerns time derivatives only. In a general field theory the Legendre transform gives
\[
L=L(Q,\partial_iQ,\ldots,u),
\]
so spatial derivative operators are not restricted by the argument above and will in general be generated by the flow. What is special in the present homogeneous reduction is that these operators are absent, leaving only the dependence on the time derivative \(u=\dot Q\). Beyond the homogeneous sector, the momentum dependence then would map into nonlinear functions of $\dot Q$, whereas spatial derivatives form an independent derivative expansion.

\bigskip
In the cosmological sector this general construction takes a particularly simple form. In the cosmological model of Sec.~\ref{sec:scope} the canonical variables are related to the original homogeneous variables by
\begin{equation}
Q=\sqrt v,
\qquad
P=2b\sqrt v,
\end{equation}
so that
\begin{equation}
v=Q^2,
\qquad
X:=b^2=\frac{P^2}{4Q^2}.
\end{equation}
The homogeneous Hamiltonian is proportional to the physical volume $v$, while its local momentum dependence is encoded in the intensive variable $b$. With the normalization of the reduced model, we therefore write
\begin{equation}
H_k(P,Q)=\tfrac23 Q^2 h_k(X).
\end{equation}
Here $h_k(X)$ contains the running kinetic dependence, while the factor $Q^2=v$ carries the extensive volume dependence.

Hamilton's equation then gives
\begin{equation}
u=\dot Q
=\frac{\partial H_k}{\partial P}
=\frac{P}{3}\,h_k'(X).
\end{equation}
For an expansion
\begin{equation}
h_k(X)=\sum_n \bar g_{n,k}X^n,
\end{equation}
this becomes
\begin{equation}
u
=
\frac{P}{3}
\left(
\bar g_{1,k}
+2\bar g_{2,k}X
+3\bar g_{3,k}X^2+\cdots
\right).
\label{eq:uP}
\end{equation}

In asymptotic safety computations one often expands the effective action in powers of the curvature, for instance through an \(f(R)\) truncation. The analogy carries over here for two reasons. First, the function \(h_k(X)\) likewise packages an infinite tower of couplings into a single function. Second, its fixed-point solution \(h_*(X)\) determines the full scale-invariant shape of the kinetic sector, just as a fixed function \(f_*(R)\) determines the curvature dependence of the gravitational action \cite{Dietz:2012fR,Falls:2014yvl}. 

The couplings in $h_k(X)$ determine the relation between momentum and velocity. As the couplings run, the shape of this relation changes with the RG scale. At a fixed point, the dimensionless couplings become scale independent, and therefore so does the corresponding dimensionless momentum--velocity relation.  This defines a candidate scale-invariant kinetic form in the chosen coordinates. Two local kinematic possibilities are:
\begin{align}
\text{regular branch:}\quad
&u\propto P+O(P^3),
\label{eq:regular-kinetic-class}\\
\text{quartic boundary branch:}\quad
&u\propto P^3+O(P^5).
\label{eq:quartic-kinetic-class}
\end{align}
In the regular case the linear momentum response is nonzero. In the quartic-leading case it vanishes and the leading response is cubic. For $Q>0$ and $\bar g_{2,k}>0$, keeping only the quartic kinetic term gives
\begin{equation}
 H=\frac{\bar g_{2,k}}{24Q^2}P^4,\qquad
 u=\frac{\bar g_{2,k}}{6Q^2}P^3,\qquad
 L=\frac34\left(\frac{6Q^2}{\bar g_{2,k}}\right)^{1/3}|u|^{4/3}.
\end{equation}
Here $H_{PP}(0)=0$ and the regular Legendre chart degenerates. This exact local relation does not by itself establish a distinct physical universality class. Its RG interpretation requires an adapted normalization and the specified source prescription.

\subsection{Running kinetic normalization}
\label{subsec:kinetic-normalization}

In LPA$'$ the wave-function factor $Z_k$ runs with the scale. In the canonical action the corresponding information sits in two places: the normalization $z_k$ of the symplectic term and the momentum dependence of the Hamiltonian. For the quadratic Hamiltonian of Eq.~\eqref{eq:quadratic-H}, for example, $z_k\dot Q=A_kP$ and hence $L_{uu}=z_k^2/A_k$. The flow changes $z_k$. We keep the symplectic term in canonical form by working at each scale with the rescaled momentum $P_D=z_kP$. The rate of this rescaling, $\eta_\Omega=-\partial_t\log z_k$, is read off from the part of the two-point function linear in the external frequency.

The rescaling feeds back into the Hamiltonian. A term of degree $2n$ in the momentum acquires a factor $z_k^{-2n}$ when written in terms of $P_D$, so at fixed $P_D$, and with $X=P^2/(4Q^2)$,
\begin{equation}
\left.\partial_t H_k\right|_{\rm rescaling}
=2\eta_\Omega X\,\partial_X H_k .
\label{eq:essential-H-transport}
\end{equation}

The flow also leaves the first-order theory space. It generates terms quadratic in the velocities, $\tfrac12 Y_{ab}(\Phi)\dot\Phi^a\dot\Phi^b$ with $Y_{ab}=Y_{ba}$, which we read off from the part of the two-point function quadratic in the external frequency. In the cosmological variables these are terms proportional to $\dot v^2$, $\dot b\,\dot v$ and $\dot b^2$. The first two are proportional to the equation of motion of the momentum, up to terms without time derivatives. We therefore remove them by a redefinition of the momentum, which changes the Hamiltonian in turn. Since the regulator is quadratic in the fluctuations, the redefinition changes it as well, and this contributes to the flow.

This procedure follows the essential RG \cite{Baldazzi:2021ydj,Baldazzi:2021orb}, in which couplings that can be changed by a field redefinition are fixed by a condition instead of being computed. We apply it in a restricted form. The volume sets the scale, so we treat it as physical and redefine only the momentum. Two redundant structures are then left over, and we drop them as part of the truncation: the $\dot b^2$ term, whose removal would require redefining the volume, and the field-dependent part of the symplectic density, of which we keep only the constant fixed at vanishing momentum and curvature. The Hamiltonian couplings that remain are therefore fixed in normalization, but we have not shown that all of them are essential. Appendix~\ref{app:projection-source} derives the resulting equations. A full essential RG treatment is left for future work.

\section{Application: reduced LQG cosmological model}
\label{sec:scope}

We now apply the general construction to the simplest setting.  The model is homogeneous gravity deparametrized by dust. The dust provides a physical clock, while the spatial volume is a physical geometric observable \cite{Brown:1994ndk,Giesel:2012hmq,Giesel:2022rxi,Han:2019improved}. This gives us  a physical evolution parameter and an independent physical ruler. In particular, the deparametrized theory comes with a distinguished physical time variable, with respect to which the fluctuation problem can be analytically continued to Euclidean time when evaluating the RG trace. The homogeneous effective Hamiltonian is related to the LQC dynamics and its derivations from full canonical gravity \cite{Ashtekar:2006iod,Ashtekar:2011kvf,Han:2019improved,Han:2021lattice}.

The homogeneous truncation keeps one canonical pair, so the functional trace becomes a one-dimensional frequency integral. This should not be confused with a one-dimensional theory of gravity: the canonical dimensions still follow from the three-dimensional spatial volume, and therefore
\begin{equation}
    k_{\rm phys}\propto v_0^{-1/3}.
\end{equation}
The dynamics will be encoded in a scale-dependent Hamiltonian-density function whose momentum dependence determines the local momentum--velocity relation. A central question is whether coarse graining generates nonlinear kinetic terms and whether their shape can become scale invariant.

\subsection{Cosmological setup and relational scale}
\label{sec:cosmo-setup-main}

We now go back to the canonical pair $(b,v)$ with one-form $b\,\dif v$. For $v>0$ define
\begin{equation}
    Q=\sqrt v,
    \qquad
    P=2b\sqrt v,
    \qquad
    b\,\dif v=P\,\dif Q.
    \label{eq:canonical-cosmo-map-main}
\end{equation}
The two variables entering the local Hamiltonian are
\begin{equation}
    X=b^2=\frac{P^2}{4Q^2},
    \qquad
    R_1=\mathcal{E}\,Q^{-4/3}=\mathcal{E}\,v^{-2/3},
    \label{eq:cosmo-invariants}
\end{equation}
where $\mathcal{E}$ is the fixed parameter characterizing the intrinsic spatial curvature of the homogeneous slice. We write the scale-dependent Hamiltonian as
\begin{equation}
    H_k(P,Q,\mathcal E)
    =
    \frac23 Q^2 h_k(X,R_1),
    \label{eq:cosmo-H-main}
\end{equation}
so that all local kinetic information is contained in the running function $h_k$.

The momentum and configuration curvatures entering the Schur operator are then
\begin{align}
    H_{PP}
    &=
    \frac13\left(h_X+2Xh_{XX}\right),
    \label{eq:cosmo-HPP-main}
    \\
    H_{PQ}
    &=
    -\frac{P}{3Q}
    \left(
        2Xh_{XX}
        +\frac43R_1h_{XR_1}
    \right),
    \\
    H_{QQ}
    &=
    \frac23
    \left[
        2h-2Xh_X-\frac{20}{9}R_1h_{R_1}
        +4X^2h_{XX}
        +\frac{16}{3}XR_1h_{XR_1}
        +\frac{16}{9}R_1^2h_{R_1R_1}
    \right].
\end{align}
These derivatives are all that the Legendre dictionary of Sec.~\ref{sec:theoryspace} requires. The fundamental variables of the calculation are $b$ and $v$: the sources, the fluctuations and the regulator are defined for them. The pair $(P,Q)$ is a change of coordinates that we apply to the resulting effective Hamiltonian, because in these coordinates the classical kinetic term has a constant coefficient and the Legendre transform takes its standard form. Since the change is nonlinear, an effective action defined with sources for $P$ and $Q$ would be a different object, and we do not use one. For example, $h_k=\bar g_0+\bar g_1b^2$ gives $H_{vv}=0$ but $H_{QQ}=4\bar g_0/3$.

We first restrict to the pure-$X$ sector, $R_1=0$, and use the first nonlinear truncation
\begin{equation}
    h_k(X)
    =
    \bar g_{0,k}
    +\bar g_{1,k}X
    +\bar g_{2,k}X^2.
    \label{eq:X2-ansatz-main}
\end{equation}
Below we write $\bar g_i\equiv\bar g_{i,k}$ for dimensionful coefficients. The dimensionless coefficients $g_i$ are introduced in Sec.~\ref{sec:homogeneous-flow-main}.
The expansion in $X=b^2$ is also natural from the viewpoint of effective loop quantum cosmology. There the classical quadratic dependence on $b$ is replaced by a bounded holonomy function, whose small-$b$ expansion contains successive even powers,
\begin{equation}
    \frac{\sin^2(\lambda b)}{\lambda^2}
    =
    b^2-\frac{\lambda^2}{3}b^4+O(b^6).
\end{equation}
The truncation \eqref{eq:X2-ansatz-main}
therefore contains the classical quadratic term together with the first holonomy-type correction. We do not impose the LQC relation between these coefficients; they are treated as independent running couplings determined by the RG flow.
In particular, here $\bar g_{0,k}$ is the momentum-independent part of the Hamiltonian, $\bar g_{1,k}$ determines the leading linear momentum--velocity response, and $\bar g_{2,k}$ is the first nonlinear correction. In this truncation,
\begin{equation}
    H_{PP}(X)
    =
    \frac{\bar g_1+6\bar g_2X}{3},
    \qquad
    L_{uu}(X)
    =
    \frac{z_k^2}{H_{PP}(X)}
    =
    \frac{3z_k^2}{\bar g_1+6\bar g_2X}.
    \label{eq:X2-residue-main}
\end{equation}
A nonzero $\bar g_2$ therefore changes the shape of the momentum--velocity relation rather than merely its overall normalization.
In the Darboux frame, $z_k=1$, and therefore
\begin{equation}
    L_{uu}(X)
    =
    \frac{1}{H_{PP}(X)}
    =
    \frac{3}{\bar g_1+6\bar g_2X}.
\end{equation}
At $X=0$,
\begin{equation}
    L_{uu}(0)=\frac{3}{\bar g_1},
    \qquad
    \left.\partial_X L_{uu}\right|_{X=0}
    =
    -\frac{18\bar g_2}{\bar g_1^2}.
\end{equation}
Thus $\bar g_1$ fixes the quadratic Lagrangian response at the origin, while $\bar g_2$ controls its first variation with the kinetic background.

The corresponding momentum--velocity relation follows directly from Hamilton's equation,
\begin{equation}
    u=\frac{P}{3}\left(\bar g_1+2\bar g_2X\right),
    \qquad
    \frac{u^2}{Q^2}
    =
    \frac{4X}{9}\left(\bar g_1+2\bar g_2X\right)^2.
    \label{eq:X-velocity-map-main}
\end{equation}
Expanding the pointwise Legendre transform around $u=0$ gives
\begin{equation}
    L(Q,u)
    =
    -\frac23 \bar g_0Q^2
    +\frac{3}{2\bar g_1}u^2
    -\frac{27\bar g_2}{8\bar g_1^4Q^2}u^4
    +O(u^6).
    \label{eq:X2-L-main}
\end{equation}
For $\bar g_2=0$, momentum and velocity are proportional. A nonzero $\bar g_2$ bends this relation and generates the first nonlinear kinetic term in the Lagrangian. Thus $\bar g_2$ measures the first deformation of the gravitational momentum--velocity law beyond the quadratic sector. 

\bigskip

In three spatial dimensions the relational scale is
\begin{equation}
k\equiv k_{\rm phys}=\xi_{\mathcal R} v_0^{-1/3},
\qquad
\widetilde v:=k^3v_0=\xi_{\mathcal R}^3.
\end{equation}
Here $v_0$ is the background physical volume and $\widetilde v$ is the number of cells introduced in Sec.~\ref{subsec:volume-hamiltonian}. For fixed $\xi_{\mathcal R}$, $\widetilde v$ is constant along the relationally constructed RG flow.

Since $t=\log k$, the scale-setting relation implies
\begin{equation}
\frac{\dif\log v_0}{\dif t}=-3 .
\label{eq:background-volume-running}
\end{equation}
The background volume $v_0$ thus changes with the scale: the region grows as $k$ is lowered (Fig.~\ref{fig:relational-cutoff}). This raises the question of how that change enters the flow. The effective action depends on $v_0$ in addition to the fields, $\Gamma_k=\Gamma_k[b,v;v_0]$, because the regulator is built from the fluctuation operator at the background. The situation is the one familiar from bimetric truncations in gravity, with $v_0$ in the role of the background metric. The flow equation gives the scale derivative of $\Gamma_k$ at fixed $v_0$. The relational rule is imposed afterwards, by evaluating the result at $v_0=(\xi_{\mathcal R}/k)^3$.

If instead $v_0$ is made to follow the rule while the scale is varied, the chain rule gives a second term,
\begin{equation}
\frac{\dif\Gamma_k}{\dif t}
=\left.\partial_t\Gamma_k\right|_{v_0}
+\frac{\dif v_0}{\dif t}\,\partial_{v_0}\Gamma_k
=\left.\partial_t\Gamma_k\right|_{v_0}
-3v_0\,\partial_{v_0}\Gamma_k .
\end{equation}
Here the scale is tied to the background, so the background dependence becomes part of the scale dependence. The second term requires the dependence of $\Gamma_k$ on $v_0$, which is not the same as its dependence on the dynamical volume $v$. In the bilocal formulation \cite{Bonanno:2026iuc} it is the derivative of $\Gamma_k$ with respect to the cutoff kernel, contracted with the change of the kernel along the relational rule. Computing it for the present regulator is left for future work, and the term is not included in the beta functions below. In this approximation the relational rule enters the flow only through the constant $\widetilde v$: the flow compares effective descriptions at different $k$ for a fixed number of cells. Throughout, derivatives with respect to the volume are taken at fixed $\mathcal E$.

\subsection{The homogeneous renormalization group flow}
\label{sec:homogeneous-flow-main}

So far we have set the spatial curvature to zero. For the flow we restore it and follow the Hamiltonian density as a function of both the momentum and the intrinsic curvature. At scale $k$ we write
\begin{equation}
x=\frac{b^2}{k^2},\qquad R=\frac{R_1}{k^2},\qquad
h(x,R)=k^{-2}h_k(k^2x,k^2R)
=\sum_{p+m\leq N}g_{pm}x^pR^m ,
\label{eq:dimensionless-h-main}
\end{equation}
where $N$ is the polynomial degree of the truncation. In the flat sector we write $g_n=g_{n0}$. 

The fluctuation trace is defined with sources linear in $(b,v)$ and with a spectral cutoff built from the first-order fluctuation operator, after continuation to Euclidean time (Appendix~\ref{app:flow-trace}). Its strength relative to the classical terms is $1/\widetilde v$: the factor arises when the trace of the homogeneous model is converted into a density, and its overall normalization is absorbed in $\widetilde v$.

The flow of the Hamiltonian density is
\begin{equation}
\beta_h=2(xh_x+Rh_R-h)+2\eta_\Omega xh_x+\mathcal U
-\frac43\,x\,c(x,R)\,h_x^2+\frac83x^2h_x\mathcal I_R[d(x,R) h_x],
\label{eq:density-flow-main}
\end{equation}
and the beta function of each coupling is the corresponding coefficient, $\beta_{pm}=[x^pR^m]\beta_h$ for $p+m\leq N$. The first term is the canonical scaling. The second is the rescaling of the momentum of Sec.~\ref{subsec:kinetic-normalization}, and $\mathcal U$ is the contribution of the fluctuation trace. The last two terms are the changes of the Hamiltonian that result from removing the $\dot v^2$ and $\dot b\,\dot v$ terms. The functions $c(x,R)$ and $d(x,R)$ are the coefficients of those two terms, Eq.~\eqref{eq:wick-aux-app}, and are polynomials of degree $N$ and $N-1$; the operation $\mathcal I_R$ is defined in Eq.~\eqref{eq:IR-operator}.

As in LPA$'$, where the anomalous dimension appears on the right-hand side of its own flow equation through $\partial_tR_k$ and is therefore fixed by an algebraic equation, the quantities $\eta_\Omega$, $c$ and $d$ are determined self-consistently. Each is defined by a projection of the two-point flow, and each enters the regulator insertion: $\eta_\Omega$ through the scale derivative of the cutoff, and all three through the field redefinition acting on the regulator. Since the insertion is linear in them, the projections form a linear system, Eq.~\eqref{eq:auxiliary-system}. Solving it for each Hamiltonian and inserting the result in Eq.~\eqref{eq:density-flow-main} gives the beta functions in terms of the couplings alone.

Importantly, under this flow even an initially quadratic Hamiltonian acquires a nonlinear dependence on the momentum. In the flat degree-two truncation, for example, $\beta_2|_{g_2=0}=-32g_1^4/(27\pi\widetilde v)+O(g_1^6)$, which does not vanish for $g_1\neq0$.

\subsection{Fixed points and phase portrait}
\label{sec:fixed-points-main}

We begin with the flat degree-two truncation, $h=g_0+g_1x+g_2x^2$, and set $\widetilde v=1/2$ unless stated otherwise; Sec.~\ref{sec:volume-dependence-main} shows that the saddle discussed below exists only for $\widetilde v\lesssim0.70$. The critical exponents follow from the stability matrix at a fixed point $g^*$,
\begin{equation}
J_{ij}=\left.\frac{\dif\beta_i}{\dif g_j}\right|_{g^*},
\end{equation}
where the derivative includes the dependence of $\eta_\Omega$, $c$ and $d$ on the couplings through Eq.~\eqref{eq:auxiliary-system}. We define the exponents $\theta_a$ as minus the eigenvalues of $J$. With $t=\log k$ a perturbation then scales as $(k/k_0)^{-\theta_a}$, so directions with $\operatorname{Re}\theta_a>0$ are relevant: they are attracted to the fixed point in the ultraviolet.

The vacuum coupling $g_0$ plays a special role. The term $g_0v$ in the Hamiltonian is linear in the fields, so it does not contribute to the fluctuation operator, and no other beta function depends on it. Its own flow is $\beta_0=-2g_0+[x^0]\,\mathcal U$, where the second term, the field-independent part of the trace, depends only on $g_1$ and $g_2$. At every fixed point it therefore takes the value $g_0^*=[x^0]\,\mathcal U/2$ and contributes one relevant direction with $\theta_0=2$. The remaining exponents, which we call kinetic, describe perturbations of $(g_1,g_2)$.

\begin{table}[!htbp]
\centering\small
\begin{tabular}{lrrrrrr}
\toprule
 & $g_0^*$ & $g_1^*$ & $g_2^*$ & $\eta_\Omega^*$ & $\theta^{\rm kin}_1$ & $\theta^{\rm kin}_2$\\
\midrule
$P_1$ & 1.16864267 & 0.48112861 & 0.02699283 & $-0.46133$ & $+2.430$ & $-4.355$\\
$P_2$ & 0.93401443 & 0.73868559 & 0.11309709 & $-0.51938$ & $-27.82$ & $-128.35$\\
$P_3$ & 0.71202405 & 0.74976305 & 0.12971775 & $-0.09393$ & $+4186.5$ & $-285.21$\\
\bottomrule
\end{tabular}
\caption{Three regular roots of the flat $N=2$ flow at $\widetilde v=1/2$. The two exponents govern perturbations of $(g_1,g_2)$. The full flat spectrum also includes the vacuum exponent $\theta_0=+2$.}
\label{tab:n2-candidates}
\end{table}

Table~\ref{tab:n2-candidates} lists the non-Gaussian fixed points we found in the region $0<g_1<3/4$, where both frequency intervals of the cutoff contribute at small fields (Appendix~\ref{app:resolution-limits}). Their Hamiltonians are similar. In the rescaled variable $y=g_1^*x$, for instance, the coefficient of $y^2$ is $g_2^*/(g_1^*)^2=0.117$, $0.207$ and $0.231$ at $P_1$, $P_2$ and $P_3$, and all three have $H_{PP}=(g_1^*+6g_2^*x)/3>0$ for $x\geq0$, so the Legendre transform is regular. Their exponents, by contrast, differ enormously: the largest kinetic exponent at $P_2$ and at $P_3$ exceeds that at $P_1$ by factors of about $30$ and $1000$.

$P_1$ is a saddle with one relevant kinetic direction. At $P_2$ both kinetic exponents are negative, so it attracts in the infrared within the $(g_1,g_2)$ plane. Its only relevant direction is the vacuum coupling, and it therefore cannot serve as an ultraviolet fixed point for the kinetic couplings. $P_3$ is formally also a saddle, but it lies very close to $g_1=3/4$, where one of the two frequency intervals of the cutoff, of half-width $\sqrt{1-4g_1/3}$ at $x=0$, closes: $3/4-g_1^*=2.37\times10^{-4}$. Near this edge the functions $c$ and $d$ become large; their highest coefficients  are $c_2=26.39$ and $d_1=-10.24$ at $P_3$, against $-0.168$ and $-0.0257$ at $P_1$. Together with the size of its exponents, this suggests that $P_3$ is an artifact of the sharp edge of the cutoff. We have not tested this by varying the truncation or the cutoff profile, and we neglect $P_3$ in what follows. 

At higher orders the fixed-point equations have many roots, and one has to decide which to follow. We identify the continuation of $P_1$ as the root whose kinetic function $h_*^{(N)}(x)$ at small $x$ changes least from one order to the next of the same parity.\footnote{Switching on one new coupling at a time instead, keeping $\beta_1=\cdots=\beta_N=0$ and imposing $(1-s)g_{N+1}+s\beta_{N+1}=0$ with $s$ from zero to one, gives the same fixed point up to $N=4$ within the odd--even alternation but a different root, with $g_1^*=0.032$, at $N=5$.} This gives two sequences of flat fixed points, one for odd and one for even degree $N$ (Table~\ref{tab:regular-continuation}).

\begin{table}[!htbp]
\centering
\small
\begin{tabular}{rrrr}
\toprule
$N$ & $g_1^*$ & $g_2^*$ & $\eta_\Omega^*$ \\
\midrule
7 & 0.20196259 & 0.03791057 & $-0.0499521$ \\
8 & 0.11361161 & 0.03082234 & $-0.0106004$ \\
9 & 0.19032846 & 0.03770892 & $-0.0427724$ \\
10 & 0.12140621 & 0.03204833 & $-0.0127433$ \\
11 & 0.18308641 & 0.03749218 & $-0.0386254$ \\
12 & 0.12661039 & 0.03279391 & $-0.0143074$ \\
13 & 0.17844019 & 0.03731329 & $-0.0360929$ \\
14 & 0.13036397 & 0.03329597 & $-0.0155031$ \\
15 & 0.17512195 & 0.03716555 & $-0.0343447$ \\
16 & 0.13320542 & 0.03365641 & $-0.0164463$ \\
\bottomrule
\end{tabular}
\caption{The fixed point $P_1$ at $\widetilde v=1/2$ as the polynomial degree $N$ is increased, for odd and even $N$. The coefficients $g_1^*$ and $g_2^*$ multiply $x$ and $x^2$ in the Hamiltonian density, and $\eta_\Omega^*$ is the anomalous dimension of the symplectic term.}
\label{tab:regular-continuation}
\end{table}

At a fixed point the dimensionless function $h_*(x)$ does not change with the scale, and the dimensionful density is $h_k(b^2)=k^2h_*(b^2/k^2)$. The momentum--velocity relation then depends on the momentum only through $b/k$, and it is fixed by the slope of $h_*$, since $\dot Q=(P/3)\,h_x$. The shape of $h_*(x)$ is therefore what we compare between orders.

As the degree increases, $g_1^*$, the slope at $x=0$, decreases along the odd sequence, from $0.202$ at $N=7$ to $0.175$ at $N=15$, and increases along the even one, from $0.114$ at $N=8$ to $0.133$ at $N=16$. The gap between the two sequences thus halves, from $0.088$ to $0.042$. Away from the origin the slope is stable as well: for $x$ up to $0.1$, $\partial_xh_*^{(N)}(x)$ changes by about $2\%$ from $N=13$ to $15$ and from $N=14$ to $16$. Whether the two sequences converge to the same fixed function remains open.

The scaling of perturbations around these fixed points is less stable than their shape. The number of relevant kinetic directions grows along both sequences, from three at $N=7$ to seven at $N=15$ and $16$, compared with one for $P_1$ in the quadratic truncation. Two caveats apply to this count. First, at each order the root was chosen by the shape of its kinetic function alone. The exponents played no role in the choice, so we cannot exclude that other roots at the same order have fewer relevant directions. And since our scheme removes only part of the redundant operators (Sec.~\ref{subsec:kinetic-normalization}), the count may include directions that are not essential. For both reasons it cannot be read as the dimension of the critical surface, which remains undetermined.

We have made two  checks of the fixed points themselves. The first concerns the truncation of $c$ and $d$. They are defined by the two-point flow as functions of $x$, but we keep only their expansion up to degree $N$. At the highest orders, $N=15$ and $16$, the truncated polynomials agree with the functions they approximate to better than $1\%$ at all sampled points, which extend to $x=0.28$. The second concerns the regulator. To test the dependence on its shape we multiplied the cutoff profile $r(y)$ of Eq.~\eqref{eq:first-order-reg-main} by $1\pm0.05\,y$, which changes the profile inside its support but leaves its edge in place. At two low orders, $N=6$ and $N=8$, this shifts $g_1^*$ by about $1\%$ and does not change the number of relevant kinetic directions. Larger deformations, the odd sequence and a regulator without a sharp edge have not been tested.

\bigskip

Besides the interacting fixed points, the flow has a Gaussian fixed point $G$, at which all momentum-dependent couplings vanish, $g_n=0$ for $n\geq1$. The Hamiltonian is then linear in the fields, the fluctuation operator reduces to the symplectic term, and the trace gives a field-independent constant. That constant fixes the vacuum coupling, $g_0=3/(2\pi\widetilde v)$. Since $g_1=0$, the kinetic term itself vanishes at $G$ and the Legendre transform is not defined there. The region of physical interest is its neighborhood at small positive $g_1$, where the Hamiltonian is nearly quadratic in the momentum.

In that neighborhood, with $g_2=O(g_1^4)$, the beta functions of the flat degree-two flow are
\begin{align}
\beta_1&=\frac{8}{3\pi\widetilde v}g_1^2+O(g_1^4),\nonumber\\
\beta_2&=2g_2-\frac{32}{27\pi\widetilde v}g_1^4
+\frac{32}{3\pi\widetilde v}g_1g_2+O(g_1^6).
\label{eq:Gaussian-nonlinear-main}
\end{align}
They follow from expanding the trace, Eq.~\eqref{eq:resolution-static-density}; $\eta_\Omega$, $c$ and $d$ contribute only to the higher-order terms. The coupling $g_1$ is marginal. For $g_1>0$ it decreases toward the infrared, but only logarithmically,
\begin{equation}
g_1(k)=\frac{g_1(k_0)}{1+\dfrac{8}{3\pi\widetilde v}\,g_1(k_0)\log(k_0/k)} ,
\end{equation}
while $g_2$ is irrelevant. Trajectories therefore approach $G$ along a single curve, $g_2=16g_1^4/(27\pi\widetilde v)+O(g_1^6)$, obtained from $\beta_2=(\dif g_2/\dif g_1)\beta_1$.

\begin{figure}[h]
\centering
\includegraphics[width=0.94\textwidth]{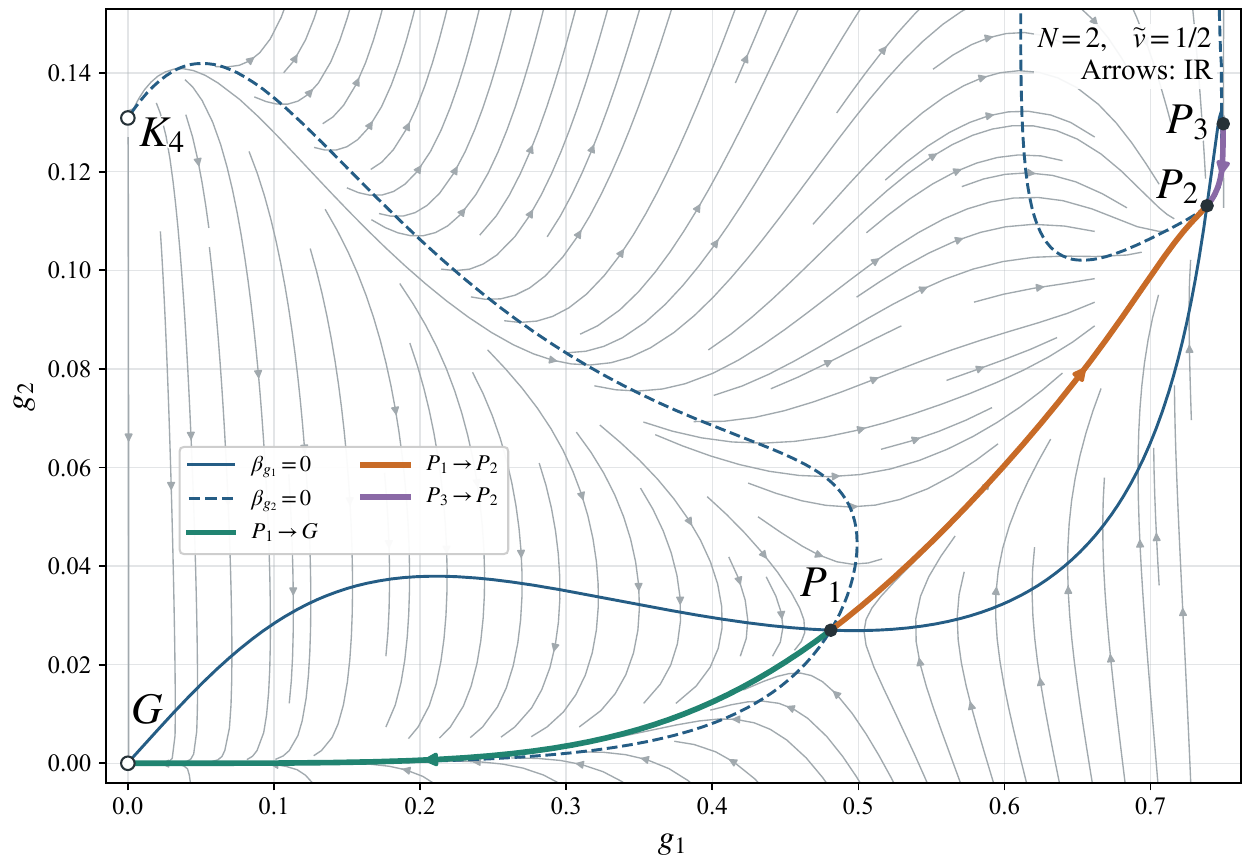}
\caption{Phase portrait of the flat degree-two flow in the $(g_1,g_2)$ plane at $\widetilde v=1/2$. Gray arrows point toward the infrared. The solid and dashed blue curves are the lines $\beta_1=0$ and $\beta_2=0$, which cross at the fixed points. The green and orange curves are the two trajectories leaving the saddle $P_1$, toward the Gaussian fixed point $G$ and to $P_2$. Open circles mark $G$ and $K_4$ on the line $g_1=0$, where the quadratic kinetic term vanishes. The  purple curve from $P_3$ to $P_2$ is shown for completeness, since $P_3$ is neglected in the text. The vacuum coupling $g_0$ is not shown.}
\label{fig:projected-phase-portrait}
\end{figure}

On this curve the Hamiltonian is quadratic in the momentum up to corrections of order $g_1^4$, and Hamilton's equations reduce to the flat dust Friedmann equation, $(\dot r/r)^2=(8g_1/27)\,\rho$ up to the vacuum term, with $r=v^{1/3}$ and $\rho=H/v$. The neighborhood of $G$ is thus a regime with classical kinetic form, in which the Newton coupling is proportional to $g_1$ and runs logarithmically. The trajectory from $P_1$ shown in Fig.~\ref{fig:projected-phase-portrait} reaches this regime and follows the curve above at small $g_1$; we find the same at degree three. For the higher-order fixed points of Table~\ref{tab:regular-continuation} the corresponding trajectory has not been computed.

With curvature included, the fixed points of degree seven and eight admit perturbations that can be tuned to reproduce the dust Friedmann equation at a reference scale $k_0$, including its curvature term. The agreement does not extend over a range of scales: it holds to within $5\%$ only for $\log(k_0/k)$ of order $10^{-7}$. The reason is the vacuum coupling, which is relevant in our scheme and grows like $k_0^2-k^2$ below $k_0$. This may be an artifact of restricting the field redefinitions to the momentum. In essential quantum Einstein gravity the vacuum energy is inessential and is removed by a rescaling of the metric \cite{Baldazzi:2021orb}; the corresponding step here is a rescaling of the volume. A full essential treatment that includes it is left for future work.

\bigskip

A second fixed point lies on the line $g_1=0$, where the Hamiltonian has no term quadratic in the momentum. This line is preserved by the flow, $\beta_1=0$, and on it the quartic coupling runs as $\beta_2=2g_2-24g_2^2/(\pi\widetilde v)$. Besides the Gaussian fixed point at $g_2=0$, this has the zero
\begin{equation}
 g_0^*=\frac{3}{2\pi\widetilde v},\qquad g_1^*=0,\qquad
 g_2^*=\frac{\pi\widetilde v}{12},\qquad\eta_\Omega^*=0.
\end{equation}
which we call $K_4$. The vacuum coupling and the anomalous dimension are the same as at $G$. At $K_4$ the Hamiltonian starts at quartic order in the momentum, $H\propto P^4/Q^2$, so the velocity is cubic in the momentum and the Lagrangian scales as $|u|^{4/3}$ (Sec.~\ref{subsec:inside-and-beyond}). Between the two fixed points $g_2$ decreases toward the infrared, so the line $g_1=0$ runs from $K_4$ to $G$.

$K_4$ is of a different kind from the fixed points of Table~\ref{tab:n2-candidates}. Since $H_{PP}$ vanishes at zero momentum, the Legendre transform is singular there, and the normalization conditions of our scheme, which are imposed at zero momentum and assume a quadratic kinetic term, are not adapted to it. We therefore do not attach a physical meaning to its critical exponents in the present coordinates, and we do not use $K_4$ in what follows.

Figure~\ref{fig:projected-phase-portrait} shows the three checked trajectories toward the IR. One branch from $P_1$ reaches the neighborhood of $G$ and agrees at small $g_1$ with Eq.~\eqref{eq:Gaussian-nonlinear-main}. The other branch from $P_1$ and the checked branch from $P_3$ approach $P_2$. The first connection and the moderate kinetic exponents motivate our focus on $P_1$ as a degree-two UV starting point. Identifying a corresponding trajectory from a higher-order candidate requires a separate boundary-value calculation.

\subsection{Dependence on the number of cells}
\label{sec:volume-dependence-main}

\begin{figure}[t]
\centering
\begin{tikzpicture}[>={Stealth[length=5pt,width=4pt]}]
 \newcommand{\cellbox}[3]{%
  \begin{scope}[shift={(#1)}]
   \pgfmathsetmacro{\side}{#2}
   \pgfmathsetmacro{\cellw}{#2/#3}
   \pgfmathtruncatemacro{\nm}{#3-1}
   \foreach \i in {1,...,\nm}{
    \draw[black!45,line width=0.3pt] (-\side/2+\i*\cellw,-\side/2)--(-\side/2+\i*\cellw,\side/2);
    \draw[black!45,line width=0.3pt] (-\side/2,-\side/2+\i*\cellw)--(\side/2,-\side/2+\i*\cellw);
   }
   \foreach \i in {0,...,\nm}{\foreach \j in {0,...,\nm}{
    \fill (-\side/2+\i*\cellw+\cellw/2,-\side/2+\j*\cellw+\cellw/2) circle[radius=0.07*\cellw];
   }}
   \draw[line width=0.8pt] (-\side/2,-\side/2) rectangle (\side/2,\side/2);
  \end{scope}}
 \cellbox{0,2.05}{1.0}{2}
 \cellbox{2.35,2.05}{1.7}{2}
 \cellbox{5.55,2.05}{2.4}{2}
 \draw[->] (0.72,2.05)--(1.28,2.05);
 \draw[->] (3.42,2.05)--(4.13,2.05);
 \cellbox{0,-1.0}{1.0}{6}
 \cellbox{2.35,-1.0}{1.7}{6}
 \cellbox{5.55,-1.0}{2.4}{6}
 \draw[->] (0.72,-1.0)--(1.28,-1.0);
 \draw[->] (3.42,-1.0)--(4.13,-1.0);
 \draw[densely dashed,black!50,line width=0.3pt] (-0.5,0.52)--(6.75,0.52);
 \node[anchor=east,align=right,font=\small] at (-0.85,2.05) {few cells\\[-1pt]small $\widetilde v$};
 \node[anchor=east,align=right,font=\small] at (-0.85,-1.0) {many cells\\[-1pt]large $\widetilde v$};
 \draw[->,line width=0.5pt] (-0.5,-2.65)--(6.75,-2.65)
   node[midway,below=2pt,font=\small] {$k$ decreases,\quad $\widetilde v=k^3v_0$ fixed};
\end{tikzpicture}
\caption{Few and many cells. As in Fig.~\ref{fig:relational-cutoff}, the region and the
cells grow together as $k$ decreases (left to right), at a fixed number of cells
$\widetilde v=k^3v_0$. Top: few cells. Bottom: many cells. Different values of
$\widetilde v$ correspond to different scale-setting rules, not to different
points on one trajectory. The cells are schematic; the model is homogeneous.}
\label{fig:cells}
\end{figure}
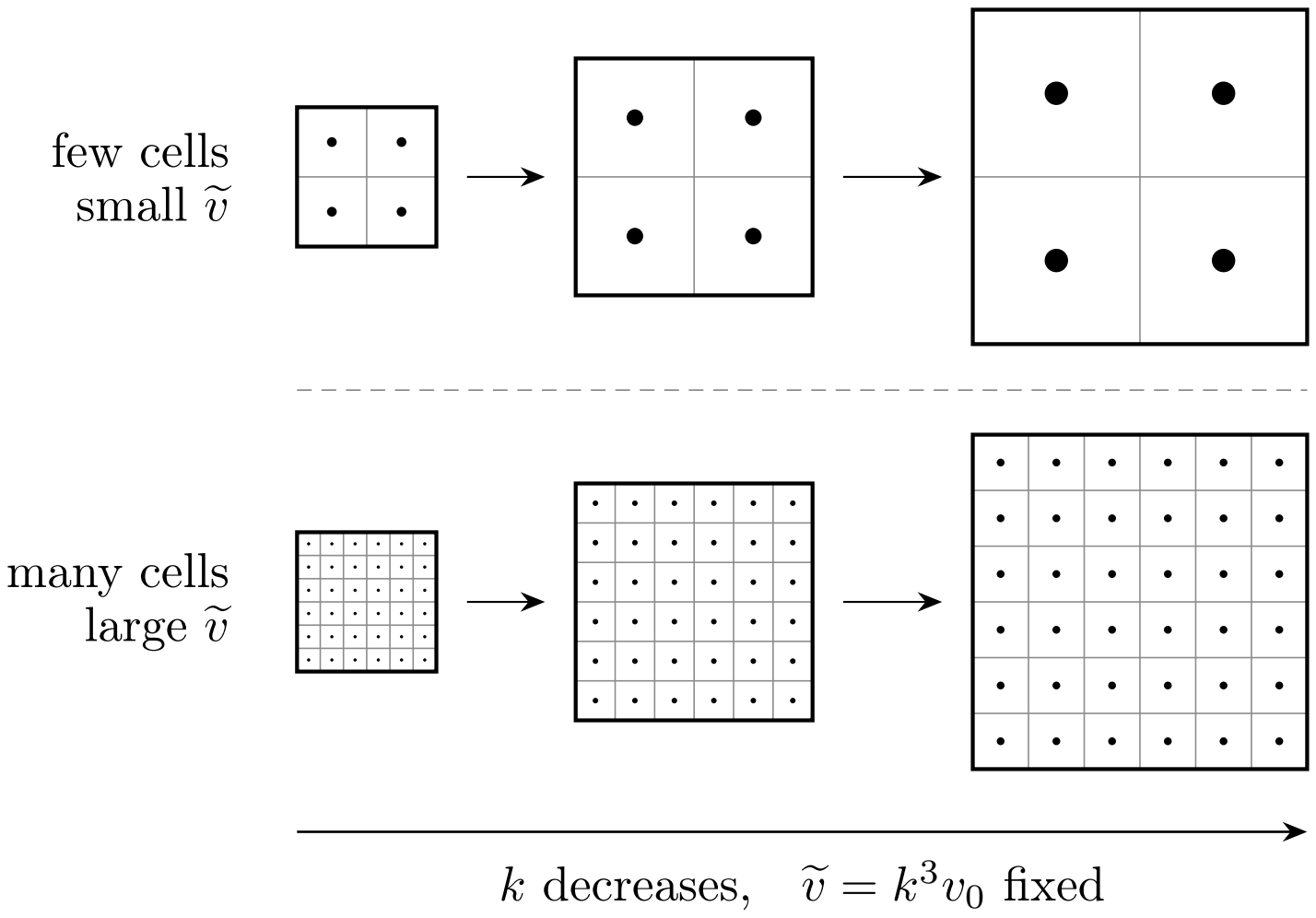

The relational rule fixes $\widetilde v=k^3v_0=\xi_{\mathcal R}^3$, the number of cells of volume $k^{-3}$ in the region, and this number stays constant along the flow. It is a free parameter of the scheme. In this subsection we ask how the fixed points depend on it. Since the fluctuation trace enters with strength $1/\widetilde v$, few cells correspond to strong fluctuations and many cells to weak ones (Fig.~\ref{fig:cells}).

Different values of $\widetilde v$ define different flows; they are not points along a single trajectory. The powers of $\widetilde v$ found below therefore describe a dependence on a scheme parameter. They are not critical exponents, and they do not describe the evolution of a universe whose volume changes. We first follow the fixed points of Sec.~\ref{sec:fixed-points-main} away from $\widetilde v=1/2$, and then study the limits of few and of many cells.

\begin{figure}[h]
\centering
\includegraphics[width=.90\textwidth]{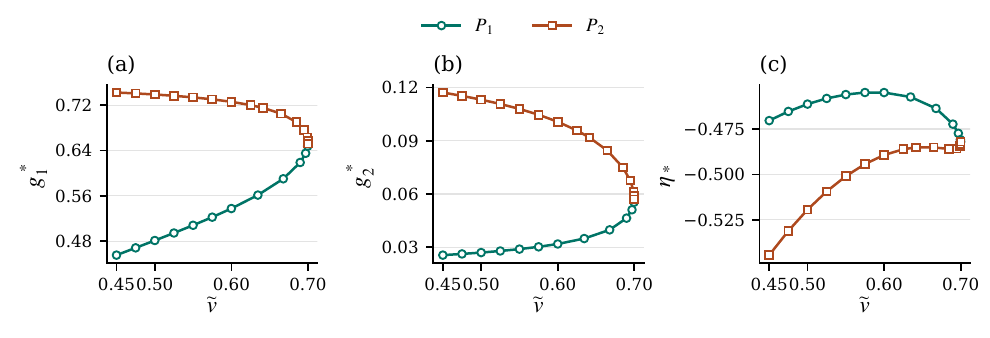}
\caption{The fixed points $P_1$ (circles) and $P_2$ (squares) of the  degree-two truncation as functions of the number of cells $\widetilde v$. They are identified at $\widetilde v=1/2$ as in Table~\ref{tab:n2-candidates} and merge at $\widetilde v\simeq0.70$, the rightmost point in each panel. Panels (a)--(c) show $g_1^*$, $g_2^*$ and $\eta_\Omega^*$.}
\label{fig:degree-two-resolution}
\end{figure}

At $\widetilde v=1/2$, $P_1$ and $P_2$ are distinct  fixed points. As $\widetilde v$ increases, $g_1^*$ rises at $P_1$ and falls at $P_2$, and the two fixed points merge at $\widetilde v\simeq0.70$, where $g_1^*\simeq0.65$ (Fig.~\ref{fig:degree-two-resolution}). Beyond this value they no longer exist (for the quadratic truncation).

\begin{figure}[h]
\centering
\includegraphics[width=\textwidth]{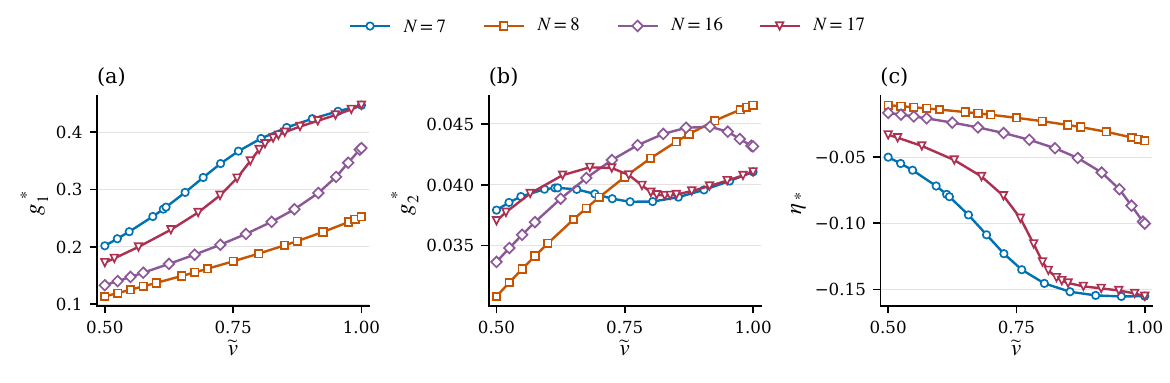}
\caption{The fixed point $P_1$ at higher polynomial degree $N$ as a function of the number of cells $\widetilde v$. Each curve follows the fixed point selected at $\widetilde v=1/2$, at fixed $N$, as $\widetilde v$ increases. Panels (a)--(c) show $g_1^*$, $g_2^*$ and $\eta_\Omega^*$.}
\label{fig:volume-scaling}
\end{figure}

At $N=7$, $8$, $16$ and $17$ we followed the fixed points selected at $\widetilde v=1/2$ up to $\widetilde v=1$ (Fig.~\ref{fig:volume-scaling}). Their couplings change considerably over this range: at $N=17$, for example, $g_1^*$ rises from $0.17259$ to $0.44725$. Whether the odd and even sequences converge to a common fixed function remains open.

These curves show the fixed point in the flat sector only. When curvature perturbations are included, the linear system \eqref{eq:auxiliary-system} that determines $\eta_\Omega$, $c$ and $d$ can become singular at particular values of $\widetilde v$, and the flow of the curvature couplings then has a pole. At $N=16$ this happens at $\widetilde v=0.49983$ and at $\widetilde v=0.50717$.  The dependence on $\widetilde v$ is therefore more involved once curvature is included, and we restrict the analysis below to the flat sector.

\bigskip

We will now analyze the small $\widetilde v$ and the large $\widetilde v$ limits separately.

\begin{figure}[!htb]
\centering
\includegraphics[width=\textwidth]{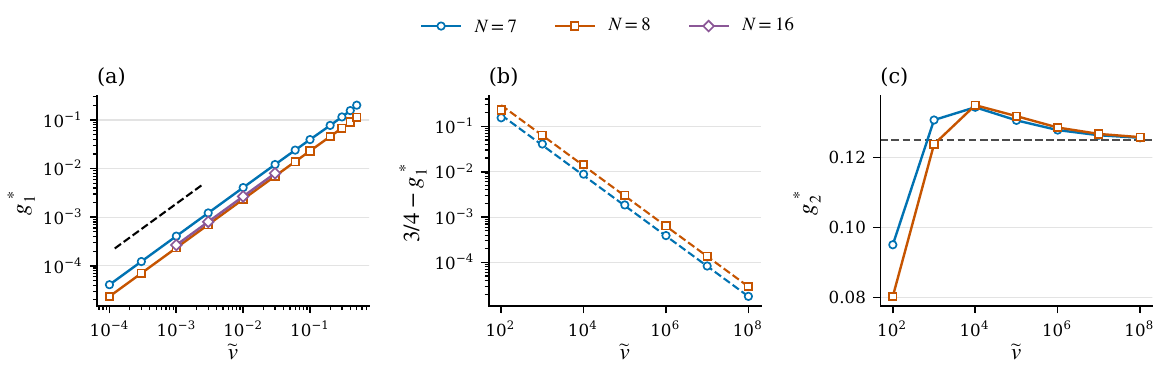}
\caption{The flat fixed points in the limits of few and of many cells. (a)~For small $\widetilde v$, $g_1^*$ at $N=7$, $8$ and $16$; the dashed line has slope one on the logarithmic axes. (b,c)~For large $\widetilde v$, the solutions at $N=7$ and $8$ approach the edge of the cutoff, $g_1^*=3/4$. The dashed curves in (b) show the predicted distance $(3E_0^{(N)}/4)\,\widetilde v^{-2/3}$, with $E_0^{(7)}=5.12$ and $E_0^{(8)}=8.42$ from Appendix~\ref{app:resolution-limits}, and the dashed line in (c) marks the limit $g_2^*=1/8$.}
\label{fig:volume-asymptotics}
\end{figure}

In the limit of few cells (small $\widetilde v$) all momentum-dependent couplings go to zero together, in proportion to $\widetilde v$. The reason is a balance between two terms. In the flat trace, Eq.~\eqref{eq:resolution-static-density}, the two square roots contain the momentum-dependent part of $h$ with opposite signs at first order. Their sum therefore starts at second order in $h-g_0$, with the prefactor $1/\widetilde v$. The canonical term $2(xh_x-h)$ is of first order. For the coefficients of $x^2$ and higher the two can balance only if $h-g_0$ is itself of order $\widetilde v$. The field-independent part of the trace, $3/(\pi\widetilde v)$, balances $-2g_0$ in the vacuum equation. For the fixed points followed here this gives
\begin{equation}
 g_0^*\sim\frac{3}{2\pi\widetilde v},\qquad
 g_n^*=\widetilde v\,a_n+o(\widetilde v)\quad(1\leq n\leq N).
 \label{eq:small-resolution-scaling}
\end{equation}
Although the couplings vanish in this limit, the equation for the rescaled function $f_N(x)=\sum_na_nx^n$ remains nonlinear, because the factor $1/\widetilde v$ compensates the smallness of the quadratic term; it is given in Eq.~\eqref{eq:small-resolution-equation}. The anomalous dimension is of order $\widetilde v$, and $\eta_\Omega$, $c$ and $d$ enter that equation only at subleading order (Appendix~\ref{app:resolution-limits}). Figure~\ref{fig:volume-asymptotics}(a) shows the linear scaling of $g_1^*$. At $N=7$ and $8$ the solutions found in this limit can be followed back to the fixed points at $\widetilde v=1/2$.

In the opposite limit of many cells (large $\widetilde v$), the solutions shown in Fig.~\ref{fig:volume-asymptotics}(b,c) approach $g_1^*=3/4$ from below. To see what is special about this value, recall that the trace receives contributions from two intervals of frequencies, one for each eigenvalue branch of the fluctuation operator, on which the cutoff acts (Appendix~\ref{app:resolution-limits}). At $x=0$ the second has half-width $\sqrt{1-4g_1/3}$. It closes at $g_1=3/4$, where that branch decouples; we call this value the edge of the cutoff. The solutions are driven there because the trace carries the factor $1/\widetilde v$ and is weak in this limit. It can still balance the canonical term where it depends strongly on the fields, and that is the case near the edge, since the width of the closing interval is the square root of a quantity that is almost zero.

Let $\delta=3/4-g_1^*$ be the distance from the edge, and let $s(x)$ be the
quantity under that square root, with $s(0)=4\delta/3$. On these solutions $s$
is of order $\delta$ and depends on $x$ only through the ratio $x/\delta$,
Eq.~\eqref{eq:boundary-resolution-support}. The square root is therefore of
order $\sqrt\delta$, and its contribution to the flow is of order
$\sqrt\delta/\widetilde v$. On the same range $h-g_0$ is close to the straight
line $3x/4$: its slope differs from $3/4$ by an amount of order $\delta$ over a
range of order $\delta$, so the deviation, and the canonical term acting on it,
are of order $\delta^2$. Equating the two gives
\begin{equation}
\delta^2\asymp\frac{\sqrt{\delta}}{\widetilde v},\qquad
\frac34-g_1^*\propto\widetilde v^{-2/3}.
\label{eq:boundary-resolution-balance}
\end{equation}
The natural variable is therefore $z=x\widetilde v^{2/3}$, in which the deviation is $\widetilde v^{-4/3}$ times a function of $z$ alone. Rewriting that function in powers of $x$ gives $g_n^*\propto\widetilde v^{2(n-2)/3}$ for $n\geq3$. The growth of these couplings reflects the short scale in $x$ on which $h$ varies, not a large value of $h$.

The same expansion fixes the limit of $g_2^*$. Consider the coefficient of $x$ in the fixed-point equation. The canonical term $2(xh_x-h)$ does not contribute to it. After the common factor $1/\widetilde v$ is removed, the closing square root
contributes $s'(0)/(2\sqrt{s(0)})$, with $s'(0)=(4g_1^*/3)^2-8g_2^*$, and all
other terms stay finite. Since $s(0)\to0$, the equation can hold only if
$s'(0)\to0$, and with $g_1^*\to3/4$ this gives $g_2^*\to1/8$.

Fits to the numerical solutions confirm both laws. For few cells ($\widetilde v\leq10^{-2}$, at $N=7$, $8$, $15$ and $16$) the power is between $0.9992$ and $0.9997$, against the predicted $1$. For many cells ($\widetilde v=10^6$ to $10^8$, at $N=7$ and $8$) it is $-0.670$, against $-2/3$. The prefactors of both laws depend on the degree.

\bigskip
A remark on the origin of these powers. One might expect them to follow from dimensional analysis, like the relation between the scale and the volume. They do not. Dimensional analysis fixes how the scale depends on the volume, $k=\xi_{\mathcal R}v_0^{-1/3}$, and how dimensionful and dimensionless couplings are related. With $h_k(X)=\sum_n\bar g_{n,k}X^n$ in the flat sector,
\begin{equation}
[\bar g_{n,k}]=L^{2n-2},\qquad
g_n=k^{2n-2}\bar g_{n,k},\qquad
\beta_n^{\rm can}=(2n-2)g_n.
\label{eq:resolution-engineering-dimensions}
\end{equation}
It says nothing about how the dimensionless fixed-point values $g_n^*$ depend on the dimensionless number $\widetilde v$. That dependence comes from the balance between the trace and the canonical term described above. The limit of few cells shows the difference clearly: all $g_n^*$ with $n\geq1$ scale with the same power of $\widetilde v$, although their canonical dimensions in Eq.~\eqref{eq:resolution-engineering-dimensions} differ.

The powers do depend on two choices made here. The strength of the trace is taken to be exactly $1/\widetilde v$, which assumes that the remaining factor in Eq.~\eqref{eq:trace-units} is constant. And the exponent $2/3$ comes from the square-root behavior of the trace at the edge of the sharp cutoff, where the width of the closing interval is proportional to $\sqrt\delta$; a regulator with a different behavior at its edge would give a different power. A different spatial dimension or the inclusion of spatial modes would likewise require the balance to be worked out again.

Finally, we checked the curvature part of the linear system \eqref{eq:auxiliary-system} along the solutions in both limits. It is nonsingular at every sampled value of $\widetilde v$. At $N=15$ and $16$, however, its determinant in some of the blocks with higher powers of the curvature ($m=8,9,10$ and $m=10,11,12$, respectively) has opposite signs at small $\widetilde v$ and at $\widetilde v=1/2$. It must therefore vanish in between, so the curvature flow has at least one pole between the two.

\section{Conclusions}
\label{sec:discussion-main}

This work addresses two related questions in the renormalization group for quantum gravity: what physical resolution the RG scale represents, and how the effective dynamics should be organized when the geometry is dynamical. Without a fixed metric the cutoff has no built-in meaning as an inverse length. We therefore separated it into a physical scale and an operator that orders fluctuations, and defined both from the same geometry; in the reduced cosmological model the observable volume provides the ruler. The idea that geometric observables set the scale is shared with canonical and spin-foam renormalization, where coarse graining acts directly on geometric data \cite{Lang:2017dym,Thiemann:2020nmh,Steinhaus:2020gse,Asante:2022wqm}, and functional RG flows for dust-deparametrized gravity have been formulated in Refs.~\cite{Ferrero:2025gaussian,Ferrero:2025efd}. The present work differs from the former by using a functional flow equation, and from the latter by building the cutoff itself from relational observables.

A canonical formulation is natural for this purpose: geometric observables are functions on phase space, and the Hamiltonian generates the physical evolution. The running object is then an effective Hamiltonian, as in earlier phase-space formulations of the functional RG \cite{Vacca:2011fx,Vacca:2012vt,Zambelli:2015ypo}. Following the essential RG \cite{Baldazzi:2021ydj,Baldazzi:2021orb}, the symplectic term is kept normalized along the flow, and the generated terms with two time derivatives are removed by a redefinition of the momentum. What flows is the Hamiltonian, and with it the kinetic law. A Hamiltonian quadratic in the momentum does not stay quadratic, so the object that runs is a whole kinetic function, as in truncations for shift-symmetric scalar and gauge fields \cite{Laporte:2022gft}, and no higher time derivatives are needed to describe it.

In the flat degree-two truncation the phase diagram is organized by four fixed points. The saddle $P_1$ has a single relevant kinetic direction, and the two trajectories leaving it run in the infrared toward the Gaussian fixed point $G$ and to the infrared attractive fixed point $P_2$. Near $G$ the Hamiltonian is quadratic in the momentum, so this trajectory ends in a regime with classical kinetic form, in which the Newton coupling runs logarithmically. A further fixed point, $K_4$, lies on the boundary where the quadratic kinetic term vanishes; its stability requires normalization conditions adapted to a quartic kinetic term and is left for future work. A third root at the edge of the cutoff, $P_3$, is likely an artifact of the sharp edge of the cutoff and was neglected.

At higher orders we followed $P_1$ up to degree sixteen by selecting, at each order, the root whose kinetic function changes least. The resulting odd and even sequences approach each other. Three points remain open: whether the two sequences converge, how the number of relevant directions behaves, since it grows with the degree, and whether $P_2$ and the trajectories of the degree-two phase diagram have counterparts at higher order. A growing or even continuous set of relevant directions is known from other reduced settings, the $f(R)$ approximation and the conformal factor \cite{Dietz:2012fR,Dietz:2016gzg}, and in the $f(R)$ case it was traced to redundant operators \cite{Dietz:2013sba}. Our model is likewise a reduced one, and the corresponding redundancy analysis remains to be done.

The scale-setting rule leaves one parameter free, the number of cells $\widetilde v$, which is constant along the flow. For few cells all kinetic couplings become proportional to $\widetilde v$; for many cells we find solutions that approach the edge of the cutoff as $\widetilde v^{-2/3}$, a power that reflects the sharp cutoff. In the degree-two truncation $P_1$ and $P_2$ merge at $\widetilde v\simeq0.70$. It would be interesting to understand whether the infrared attractive fixed point $P_2$, and this merger, are related to the fixed point of covariant loop quantum gravity at which the spin-foam amplitude becomes topological at leading order \cite{Han:2026hyq}.

Curvature is included in the flow through the dependence of the Hamiltonian density on $R$, and at isolated values of $\widetilde v$ the flow of the curvature couplings has poles. At degrees seven and eight the  couplings can be tuned to reproduce the dust Friedmann equation at one scale, but the agreement is lost within $\log(k_0/k)$ of order $10^{-7}$, because the vacuum coupling is relevant in our scheme. This may be an artifact of redefining only the momentum: in essential quantum Einstein gravity the vacuum energy is inessential \cite{Baldazzi:2021orb}, and the corresponding step here would be a rescaling of the volume.

The construction opens several directions, each of which addresses a specific limitation of the present calculation.  Making the background volume follow the geometric scale prescription adds a term to the flow that the bilocal formulation \cite{Bonanno:2026iuc} is designed to compute. The volume and the dust clock are one choice of ruler and of reference frame; the frame-covariant formulation of Ref.~\cite{Aguilar-Gutierrez:2026svf} provides a setting in which to ask which results are independent of this choice. A regulator without a sharp edge would show which features are tied to the cutoff. A complete essential scheme, including a redefinition of the volume, would identify the essential couplings, and with them the dimension of the critical surface and the status of the vacuum coupling. Solving the fixed-point equation as a differential equation, instead of expanding in polynomials, would settle which roots correspond to global fixed functions. Finally, an inhomogeneous extension would bring in spatial modes and let the dynamical geometry enter both the spatial spectrum and the resolution, connecting to the cosmological perturbations derived from full LQG \cite{Han:2020perturbations}.

\section*{Acknowledgments}
We would like to thank Sergio Aguilar-Gutierrez,  Philipp Höhn and Luca Marchetti for fruitful discussions. This work receives supports from the National Science Foundation through grant PHY-2512890, National Natural Science Foundation of China (Grant No. 12505081), and from the Center for SpaceTime and the Quantum (CSTQ). This work is also supported by the WithOut SpaceTime (WOST) project (https://withoutspacetime.org), Grant ID\# 63683 from the John Templeton Foundation (JTF). The opinions expressed in this work are those of the author(s) and do not necessarily reflect the views of the John Templeton Foundation. 
Large language models (ChatGPT and Claude) were used to assist with the
revision of the text and with the checking of symbolic algebra and numerical
code. All equations, derivations and numerical results were verified by the
authors, who take full responsibility for the content.

\appendix

\section{The Hamiltonian--Lagrangian correspondence}
\label{app:hamiltonian-lagrangian}

In this appendix we give the details behind two statements of
Sec.~\ref{sec:theoryspace}. First, we eliminate the momentum fluctuation from
the canonical action at quadratic order and show that the result is the
two-point operator of the Lagrangian $L_k(Q,u)$, including the ordering of time
derivatives on a time-dependent background. Second, we repeat the elimination
for a quadratic Hamiltonian in the presence of a cutoff and show that a cutoff
on the momentum reappears in both the kinetic term and the measure for $Q$.

At a given scale $k$ the velocity $u=\dot Q$ and the momentum are related by
$z_ku=H_P$. Consider a small fluctuation $\delta Q$ around a time-dependent
background that satisfies this relation. Linearizing it gives the accompanying
momentum fluctuation,
\begin{equation}
 z_k\,\delta\dot Q=H_{PP}\,\delta P+H_{PQ}\,\delta Q .
 \label{eq:linearized-momentum-app}
\end{equation}
Where $H_{PP}\ne0$ this can be solved for $\delta P$ and inserted in the
quadratic action. In particular, at fixed $Q$ a change $\delta u$ of the
velocity changes the momentum conjugate to $Q$ by
$z_k\,\delta P=(z_k^2/H_{PP})\,\delta u$, which gives the Lagrangian kinetic
coefficient $L_{uu}=z_k^2/H_{PP}$. When this coefficient is compared between
scales at the same $Q$ and $u$, $H_{PP}$ has to be evaluated, at each scale, at
the momentum that solves $H_P=z_ku$.

On a time-dependent background the elimination also determines where the time
derivatives act. With the sign convention of Eq.~\eqref{eq:canonical-hessian},
the two-point operator for the configuration fluctuation is
\begin{align}
 K_Q
 &=H_{QQ}-(H_{PQ}+z_k\partial_T)\,H_{PP}^{-1}\,(H_{PQ}-z_k\partial_T)
 \nonumber\\*
 &=\partial_T L_{uu}\partial_T-L_{QQ}+\frac{\dif L_{Qu}}{\dif T}
 =-K_L .
 \label{eq:app-schur-result}
\end{align}
The last term is the time derivative of the background coefficient
$L_{Qu}=-z_kH_{PQ}/H_{PP}$; it arises when $\partial_T$ in the first line acts
on $H_{PQ}/H_{PP}$. The operator obtained from the canonical action therefore
agrees, up to the overall sign, with the one computed directly from
$L_k(Q,u)$, wherever $H_{PP}\neq0$. At the quartic boundary, where
$H_{PP}(0)=0$, Eq.~\eqref{eq:linearized-momentum-app} cannot be solved for the
momentum fluctuation at the origin, and the elimination fails there.

The elimination can also be carried out with a cutoff present. Take the
quadratic Hamiltonian of Sec.~\ref{subsec:inside-and-beyond},
$H_k=V_k(Q)+A_k(Q)P^2/2$, in a Euclidean phase-space integral, and add the
local cutoff terms $r_P P^2/2$ and $r_Q Q^2/2$. The terms containing $P$ are
then $(A_k+r_P)P^2/2-\ii z_kP Q'$, with $Q'=\partial_\tau Q$. For $A_k>0$ and
$A_k+r_P>0$ we complete the square and integrate over real $P$, which gives
the weight for $Q$,
\begin{equation}
 \mathcal DQ\,\big[\Det(A_k+r_P)\big]^{-1/2}
 \exp\!\left\{-\int\dif\tau\left[
 \frac{z_k^2}{2(A_k+r_P)}(Q')^2+V_k(Q)+\frac12 r_Q Q^2
 \right]\right\},
 \label{eq:induced-weight-app}
\end{equation}
up to a field-independent factor. For $r_P=0$ the kinetic coefficient is
$L_{uu}=z_k^2/A_k$, as above. For $r_P\neq0$ the cutoff on the momentum appears
twice: in the kinetic coefficient and, through the determinant, in the measure
for $Q$. This is the sense in which eliminating the momentum and introducing
the regulator do not commute (Sec.~\ref{subsec:ansatz}). In the cosmological
flow the cutoff is imposed directly on the pair of phase-space fluctuations,
as described in Appendix~\ref{app:flow-trace}.

\section{Derivation of the  Hamiltonian flow}
\label{app:projection-source}

In this appendix we derive the flow of the Hamiltonian density,
Eq.~\eqref{eq:density-flow-main}. The derivation has three steps. In
Appendix~\ref{app:darboux-transport} we rescale the momentum so that the
symplectic term keeps unit coefficient; this defines $\eta_\Omega$. In
Appendix~\ref{app:velocity-sources} we show that the terms with two time
derivatives generated by the trace can be removed by a redefinition of the
momentum, which leaves local terms in the Hamiltonian; this defines the
functions $c$ and $d$. In Appendix~\ref{app:flow-trace} we construct the
fluctuation operator and the cutoff, evaluate the trace, and obtain a closed
system for $\eta_\Omega$, $c$, $d$ and the Hamiltonian density. Finally, in
Appendix~\ref{app:resolution-limits} we derive the limits of few and many cells
used in Sec.~\ref{sec:volume-dependence-main}.

\subsection{Keeping the symplectic term normalized}
\label{app:darboux-transport}

We follow one RG step in the cosmological variables $(b,v)$. If the variables
are not rescaled along the flow, the symplectic term becomes $z_k b\dot v$. Let
$\beta_z$ denote the change per unit RG time of the field-independent part of
its coefficient. To bring the coefficient back to one we rescale the momentum
and leave the physical volume untouched: the new momentum is $b_D=z_k b$. At
fixed $b_D$ the original momentum then changes at the rate
$\Psi^b=(\partial_t b)_{b_D}=\eta_\Omega b$. This rescaling contributes
$\eta_\Omega z_k$ to the flow of the symplectic coefficient, so the coefficient
stays normalized if
\begin{equation}
 \beta_z+\eta_\Omega z_k=0 .
 \label{eq:eta-omega}
\end{equation}
The same change of variables acts on the Hamiltonian, whose flow acquires the
term $\eta_\Omega b\,\partial_b H_k$. In terms of the density this is the term
$2\eta_\Omega xh_x$ in Eq.~\eqref{eq:density-flow-main}. The condition
\eqref{eq:eta-omega} is imposed at $b=0$ and $R_1=0$. Thus $\eta_\Omega$ is a
single number at each point of coupling space, not a function of the fields,
and it can vary along the RG trajectory.

The RG step is evaluated in Euclidean time. We continue the momentum as
$b=\ii p$, and the original linear sources in the same way. In units in which the reference volume and the frequency radius are one, the
first-order action of Eq.~\eqref{eq:homogeneous-density-action} in the normalized frame $z_k=1$
becomes, after the continuation $T=-\ii\tau$ and $b=\ii p$,
$\ii\Gamma_k=-\Gamma_E$, where $\Gamma_E$ and its momentum derivative are
\begin{equation}
 \Gamma_E=\int\dif\tau\,\big[pv'+H_E(p,v)\big],\qquad
 H_E=\frac23v h(-p^2,R),\qquad
 E_p:=\frac{\delta\Gamma_E}{\delta p}=v'+H_{E,p}.
 \label{eq:euclidean-momentum-flow-app}
\end{equation}
Here a prime denotes $\partial_\tau$, and $R=\mathcal E v^{-2/3}$ in these
units. All volume derivatives below are taken at fixed $\mathcal E$. The functional derivative $E_p$ is the left-hand side of the equation of
motion of $p$; it gives the response of the action to a local change of the
momentum, and it is the main tool of the next subsection. Setting $E_p=0$
gives the Euclidean relation between momentum and velocity, $v'=-H_{E,p}$.

\subsection{Absorbing the generated velocity terms}
\label{app:velocity-sources}

The trace is evaluated with $p$ and $v$ as independent mean fields. Besides
changing the Hamiltonian and the symplectic coefficient, it generates terms
with two time derivatives. In this subsection we show how these terms are
removed by a redefinition of the momentum, and what they leave behind in the
Hamiltonian.

At quadratic order in the external frequency $\nu$ the trace can generate a
volume term $\tfrac12Y_{vv,E}(p,v)(v')^2$ and a mixed term $C_E(p,v)p'v'$. Here
$Y_{vv,E}$ and $C_E=Y_{pv,E}$ are the $\nu^2$ coefficients of the Euclidean
$vv$ and $pv$ two-point flows, respectively; they measure what is generated in
one RG step. The part of the mixed two-point flow that is linear in $\nu$ is
treated separately: it determines the symplectic normalization of
Appendix~\ref{app:darboux-transport}.

It is useful to see first what these terms mean in the Lagrangian description.
The usual wave-function factor of the volume is the coefficient of $v''$ in the
volume equation. On a regular branch, $u=v'=-H_{E,p}$ determines $p=f(v,u)$,
and the local action has the Lagrangian $L_E(v,u)=f u+H_E(f,v)$. Since
$L_{E,u}=f$, its volume equation is
\[
 \frac{\delta}{\delta v}\int\dif\tau\, L_E
   =L_{E,v}-u L_{E,uv}-Z_v\,v'',\qquad
 Z_v=L_{E,uu}=f_{,u}=-\frac{1}{H_{E,pp}(f,v)} .
\]
Equivalently, $Z_v$ multiplies $\nu^2$ in the quadratic volume kernel of the
reduced local action on a constant background. In the same variables the mixed
term reads $C_E p'v'=C_E(f,v)\big[f_{,u}u v''+f_{,v}u^2\big]$. It contains an
acceleration, and integrating that part by parts differentiates its
field-dependent coefficient. We keep this field dependence in the phase-space
calculation below.

We now remove the two generated terms in turn. Both steps use the identity
$v'=E_p-H_{E,p}$, which is the definition of $E_p$ in
Eq.~\eqref{eq:euclidean-momentum-flow-app}. For the volume term it gives
\begin{equation}
 \tfrac12Y_{vv,E}(v')^2
 =\tfrac12Y_{vv,E}H_{E,p}^{\,2}
  +\tfrac12Y_{vv,E}(v'-H_{E,p})E_p .
 \label{eq:volume-source-decomposition}
\end{equation}
The first term on the right-hand side contains no time derivative and is a
change of the Hamiltonian. The second is proportional to $E_p$, and a term of
this form can be removed by redefining the momentum: an infinitesimal change
$\Psi^p$ of the momentum contributes $\int\dif\tau\,\Psi^p E_p$ to the running
action. Including $\tfrac12Y_{vv,E}(H_{E,p}-v')$ in $\Psi^p$ therefore cancels
the last term in Eq.~\eqref{eq:volume-source-decomposition}.

For the mixed term we proceed in the same way and write
$C_Ep'v'=C_Ep'E_p-C_EH_{E,p}p'$. The first term is again proportional to $E_p$.
The second still contains $p'$, and we integrate it by parts. For this we take
the primitive at fixed volume,
$\mathcal W(p,v)=\int_0^p\dif q\,C_E(q,v)H_{E,p}(q,v)$. Because $\mathcal W$
also depends on the volume, the integration by parts leaves a term
$\mathcal W_{,v}v'$, which we rewrite with the same identity. The result is
\begin{equation}
 C_Ep'v'=(C_Ep'+\mathcal W_{,v})E_p
          -\mathcal W_{,v}H_{E,p}-\partial_\tau\mathcal W .
\end{equation}
For periodic fields or vanishing boundary contribution the total derivative
integrates to zero. Both decompositions hold for arbitrary field histories.
Collecting the terms proportional to $E_p$, together with the rescaling of
Appendix~\ref{app:darboux-transport}, gives the redefinition of the momentum;
the remaining terms give the local change of the Hamiltonian:
\begin{align}
 \Psi^p&=\eta_\Omega p+\tfrac12Y_{vv,E}(H_{E,p}-v')
                  -C_Ep'-\mathcal W_{,v},\qquad \Psi^v=0 ,
 \label{eq:generator-app}\\
 \left.\partial_t H_E\right|_{\rm local}
   &=\eta_\Omega pH_{E,p}+\tfrac12Y_{vv,E}H_{E,p}^{\,2}
                           -\mathcal W_{,v}H_{E,p} .
 \label{eq:generator-identity-app}
\end{align}
The volume is not redefined.

We can now return to the wave-function factor $Z_v$ and identify what the two
generated terms contribute to it. Vary the local Lagrangian at fixed $v,u$.
The variation of $f$ drops out because $u+H_{E,p}=0$. Inserting
Eq.~\eqref{eq:generator-identity-app} and taking two velocity derivatives gives
the local contribution to the flow of $Z_v$,
\begin{equation}
 \left.\partial_t Z_v\right|_{Y,C}^{\rm local}
   =\frac{\partial^2}{\partial u^2}
     \left[\frac12 Y_{vv,E}(f,v)u^2+u\,\mathcal W_{,v}(f,v)\right]_{v\ {\rm fixed}} .
 \label{eq:volume-wfr-sources-app}
\end{equation}
Here $\mathcal W_{,v}$ is first evaluated at fixed $p$. Both $u$ derivatives
then act through $p=f(v,u)$ as well as on the explicit powers of $u$. The
second term shows how the mixed term can feed the coefficient of $v''$. On the
regular parity-symmetric branch at $p=u=0$, $H_{E,p}$ and $C_E$ are odd, so
$\mathcal W_{,v}=O(p^3)$ and only $Y_{vv,E}(0,v)$ survives in
Eq.~\eqref{eq:volume-wfr-sources-app}. The symplectic rescaling and the loop
density also enter the full Hamiltonian flow.

Other terms with two time derivatives are treated as follows. A term linear in
the acceleration, $A(p,v)p''$, reduces by integration by parts to
$-A_{,p}(p')^2-A_{,v}p'v'$ up to a boundary term, so its mixed part is already
included. A $(p')^2$ term is not included. It contains
$(f_{,u}v''+f_{,v}u)^2$: it generates a squared acceleration and can also
affect the two-derivative response when $f_{,v}\ne0$. Omitting it is a choice
of truncation. An independent $(p'')^2$ term enters the canonical two-point
function at order $\nu^4$.

It remains to express the result in the variables of the main text. Put
$x=-p^2$ and set
\begin{equation}
 Y_{vv,E}=c(x,R)/v,\qquad C_E=-p\,d(x,R).
 \label{eq:wick-aux-app}
\end{equation}
Here $c$ and $d$ are even functions of the momentum; they are determined by the
two-point projections in Eq.~\eqref{eq:aux-projectors-app} below. If $C_L$
denotes the coefficient of $\dot b\dot v$ in Lorentzian time, continuation of
its momentum leg gives $C_E(p)=\ii C_L(\ii p)$. With these definitions the
primitive $\mathcal W$ can be computed term by term. Since
$H_{E,p}=-4vp h_x/3$, a monomial $w_{nm}x^nR^m$ in $d h_x$ contributes
$4v p^3 w_{nm}x^nR^m/[3(2n+3)]$ to $\mathcal W$. The volume derivative at fixed
$\mathcal E$ acts on $vR^m$ and supplies the factor $1-2m/3$. This defines the
operation that appears in the mixed contribution,
\begin{equation}
 \mathcal I_R\!\left[\sum_{n,m} w_{nm}x^nR^m\right]
 =\sum_{n,m}\frac{1-2m/3}{2n+3} w_{nm}x^nR^m .
 \label{eq:IR-operator}
\end{equation}
Multiplying Eq.~\eqref{eq:generator-identity-app} by $3/(2v)$ now gives the
local terms in the flow of $h$,
\begin{equation}
 2\eta_\Omega xh_x-\frac43 x c\,h_x^2
              +\frac83 x^2 h_x\mathcal I_R[d h_x].
 \label{eq:local-density-flow-app}
\end{equation}
The first term comes from the rescaling of the momentum, the second from the
volume term and the third from the mixed term.

\subsection{The fluctuation operator and the  flow}
\label{app:flow-trace}

In this subsection we compute the loop contribution and close the system. We
construct the fluctuation operator and the cutoff, write the trace including
the effect of the momentum redefinition on the regulator, and project it onto
$\eta_\Omega$, $c$, $d$ and the Hamiltonian density.

We return to the original cosmological variables $(b,v)$, in which the sources
are linear. To construct the fluctuation operator, we expand the Hamiltonian
$H_k=2v h_k(b^2,R_1)/3$ about a constant background $(b_0,v_0)$. A change of
volume at fixed $\mathcal E$ also changes the intrinsic curvature, with
$\delta R_1=-2R_{1,0}\delta v/(3v_0)$, so volume derivatives also act on $h_k$
through $R_1$. The Hessian of the Hamiltonian in these variables is therefore
\begin{equation}
 \left.H_k^{(2)}\right|_0=\frac{2}{3}
 \begin{pmatrix}
 v_0 h_{bb} & h_b-\frac{2}{3}R_{1,0}h_{bR_1}\\[3pt]
 h_b-\frac{2}{3}R_{1,0}h_{bR_1} &
 \dfrac{2R_{1,0}}{9v_0}\big(2R_{1,0}h_{R_1R_1}-h_{R_1}\big)
 \end{pmatrix}_{\!0}.
 \label{eq:bv-hessian-app}
\end{equation}
Here a subscript $0$ denotes evaluation on the constant background,
$b=b_0$, $v=v_0$ and $R_1=R_{1,0}=\mathcal E v_0^{-2/3}$, and $h_b$ denotes the
derivative of $h_k(b^2,R_1)$ with respect to $b$ at fixed $R_1$. The static part of the Lorentzian action contributes the negative
of this matrix. The two diagonal entries carry opposite explicit powers of the
background volume. We absorb these factors by rescaling the fluctuations,
\begin{equation}
 \delta b=v_0^{-1/2}\delta\hat b,\qquad
 \delta v=v_0^{1/2}\delta\hat v .
 \label{eq:bv-rescale-app}
\end{equation}
This rescaling has unit Jacobian and preserves $\delta b\,\delta\dot v$ on the
constant background. It fixes the basis of fluctuations in which the cutoff is
imposed at a given $v_0$. It should not be confused with the running symplectic
normalization, which is determined by Eq.~\eqref{eq:eta-omega}.

With the Euclidean continuation of Eq.~\eqref{eq:euclidean-momentum-flow-app},
let $\phi=(p,v)$ be the mean fields and $\bar\phi=(\bar p,\bar v)$ the
regulator background, which is kept independent. In the reference units
$v_0=1$ the first-order fluctuation operator and its value at the regulator
background are
\begin{equation}
 K_\phi=\Sigma\partial_\tau+H_E^{(2)}(\phi),\qquad
 \Sigma=\begin{pmatrix}0&1\\-1&0\end{pmatrix},\qquad D=K_{\bar\phi}.
\end{equation}
For example, in the flat sector $H_E=vF(p)$ with $F(p)=2h(-p^2,0)/3$. The
entries of $H_E^{(2)}$ are then $vF_{,pp}$, $F_{,p}$ and zero in the $pp$,
$pv$ and $vv$ components, respectively. In particular, an additive constant in
$h$ drops out of the fluctuation operator.

On the real Euclidean spectral branch $D$ is self-adjoint in the inner product
$\int\dif\tau\,\delta\hat\phi^\dagger\delta\hat\phi$, and the cutoff is defined
on its spectrum. We use the optimized shape function of Ref.~\cite{Litim:2001bgr}, applied to
the first-order operator $D$,
\begin{equation}
 R_H=D\, r(D^2/\kappa_k^2),\qquad
 r(y)=(y^{-1}-1)\theta(1-y),\qquad
 G_\phi=(K_\phi+R_H)^{-1}.
 \label{eq:first-order-reg-main}
\end{equation}
Because $D$ is of first order while the argument of $r$ is its square, an
eigenvalue of $D$ with magnitude below $\kappa_k$ is replaced by $\kappa_k^2$
divided by that eigenvalue, and not by a constant as for a second-order
operator. The other eigenvalues are unchanged.
We first evaluate the spectral functions for real
Euclidean momentum and then continue their coefficients to $p^2=-x$. This
prescription defines the flow at the level of operators. A path-integral
realization would in addition require a compatible measure and integration
contour.

The trace is multiplied by the dimensionless factor $\lambda=1/\widetilde v$.
To see where it comes from, restore the common prefactor $\mathcal N$ in the
action $\mathcal N\int\dif T\,[b\dot v-2vh_k/3]$. With $[v]=L^3$, $[b]=L^{-1}$
and $[h_k]=L^{-2}$ one has $[\mathcal N]=L^{-2}$. A frequency trace per unit
time is proportional to $\kappa_k$, so its contribution to the dimensionless
Hamiltonian density carries the factor
\begin{equation}
 \frac{\kappa_k}{\mathcal N v_0 k^2}
 =\frac{1}{\widetilde v}\frac{\kappa_k}{k}\frac{k^2}{\mathcal N}.
 \label{eq:trace-units}
\end{equation}
The first factor is the inverse number of cells. The remaining product
$(\kappa_k/k)(k^2/\mathcal N)$ is held fixed along the flow and set to one in
our reference units. A match to a dimensionful physical action would fix its
value.

Two effects enter the scale derivative of the regulator. The first is the
explicit scale dependence of the cutoff profile: in the normalized frame we
prescribe $\partial_t\log\kappa_k^2=2-\eta_\Omega$, holding $D$ fixed in that
derivative. The second comes from the redefinition of the momentum. The
regulator is a quadratic form on the fluctuating fields, so under the
infinitesimal momentum change its two arguments contribute
$\mathscr J^\dagger R_H+R_H\mathscr J$, where
$\mathscr J=\delta\Psi/\delta\phi$. Solving for the regulator insertion at
fixed fields subtracts these two terms from the prescribed profile derivative.
With the pullback convention of Eq.~\eqref{eq:generator-app}, the local
contribution to the flow of the action is $+\int\dif\tau\,\Psi^p E_p$ and its
loop contribution, at $\kappa_k=1$, is
\begin{align}
 \mathcal F[\phi;\bar\phi]&=\frac{\lambda}{2}\Tr(G_\phi\mathcal S_\phi),\nonumber\\
 \mathcal S_\phi&=(2-\eta_\Omega)D^{-1}\theta(1-D^2)
                         -\mathscr J^\dagger R_H-R_H\mathscr J .
 \label{eq:full-source-app}
\end{align}
The regulator background is held fixed throughout the mean-field variations.
The adjoint in Eq.~\eqref{eq:full-source-app} acts on the differential
operators in $\mathscr J$ as well as on component indices. In particular,
$(f\partial_\tau)^\dagger=-f\partial_\tau-(\partial_\tau f)$ for real $f$ and
the stated boundary conditions. At a zero eigenvalue the products in the trace
are evaluated by their combined limit.

Evaluated on constant fields, $\mathcal F$ gives the loop contribution to the
Hamiltonian density. To obtain $\eta_\Omega$, $c$ and $d$ we need its second
variation. We vary $\mathcal F$ twice at fixed $\bar\phi$ and fixed rate
coefficients, and then set $\phi=\bar\phi$. The polynomials $c,d$ in $\Psi$
retain their field dependence during this variation. For
$V_a=\delta_a K_\phi$, $V_{ab}=\delta_a\delta_b K_\phi$ and $G=G_\phi$ this
gives
\begin{align}
 \mathcal F_{ab}=\frac{\lambda}{2}\Tr\big[&
 GV_aGV_bG\mathcal S+GV_bGV_aG\mathcal S-GV_{ab}G\mathcal S\nonumber\\
 &-GV_aG\mathcal S_b-GV_bG\mathcal S_a+G\mathcal S_{ab}\big].
 \label{eq:full-two-point-app}
\end{align}
Here $\mathcal S_a=-(\mathscr J_a^\dagger R_H+R_H\mathscr J_a)$ and likewise
for $\mathcal S_{ab}$. The first three terms come from the variation of the
propagator. The last three account for the variation of the momentum change
itself.

The three quantities are read off from the dependence of $\mathcal F_{ab}$ on
the external frequency $\nu$. For ordered external legs $p(+\nu),v(-\nu)$ the
symplectic term is $-\ii\nu z_k$. Its normalization condition,
Eq.~\eqref{eq:eta-omega}, therefore picks out the coefficient of $+\ii\nu$ in
the mixed loop flow at $z_k=1$ and $p=R=0$. The even coefficients at order
$\nu^2$ give $Y_{vv,E}$ and $C_E$ of Eq.~\eqref{eq:wick-aux-app}. At reference
volume one the projections read
\begin{align}
 \eta_\Omega &=
 \left.\lim_{\nu\to0}\frac{\mathcal F_{pv}(\nu)-\mathcal F_{pv}(-\nu)}
                         {2\ii\nu}\right|_{p=0,R=0},\nonumber\\*
 \mathcal Y_{ab}&=\lim_{\nu\to0}
 \frac{\big[\mathcal F_{ab}(\nu)+\mathcal F_{ab}(-\nu)\big]/2-\mathcal F_{ab}(0)}
      {\nu^2},\nonumber\\*
 c&=\Pi_N\mathcal Y_{vv},\qquad
 d=\Pi_{N-1}[-\mathcal Y_{pv}/p],\qquad p^2=-x .
 \label{eq:aux-projectors-app}
\end{align}
Here $\Pi_N$ retains total degree at most $N$ in $(x,R)$. The mixed row is odd
in $p$, so division by $p$ extracts its even coefficient, including at the
origin by continuation.

These projections do not yet give $\eta_\Omega$, $c$ and $d$ explicitly,
because their right-hand sides contain the same quantities: they enter
$\mathcal S$ through the factor $2-\eta_\Omega$ and through $\mathscr J$. The
dependence is linear, however. For a given $h$, the propagator depends only on
the Hamiltonian coefficients $g$, while $\mathcal S$ is affine in the rates
$r=(\eta_\Omega,\{c_{nm}\},\{d_{nm}\})^{\mathsf T}$. We extract the constant
and linear columns of the projections \emph{per unit $\lambda$} and denote them
by $Q_0$ and $Q_r$. The same functional evaluated on constant fields has time
density $U_E$ and gives $\mathcal U=3U_E/(2\bar v)$. Denoting the corresponding
Hamiltonian density columns per unit $\lambda$ by $M$, we obtain
\begin{equation}
 A(g)r=\lambda Q_0(g),\qquad A=\mathbf1-\lambda Q_r(g),\qquad
 \mathcal U=\lambda M(g)(1,r)^{\mathsf T}.
 \label{eq:auxiliary-system}
\end{equation}
Where $A$ is invertible, these conditions determine all rates from $h$. We add
the loop density $\mathcal U$ to the local terms in
Eq.~\eqref{eq:local-density-flow-app}. Finally, differentiating
$k^{-2}h_k(k^2x,k^2R)$ at fixed $x,R$ supplies the canonical scaling. The
closed flow is
\begin{equation}
 \partial_t h=\Pi_N\!\left[
 2(xh_x+Rh_R-h)+2\eta_\Omega xh_x+\mathcal U
 -\frac43 xc\,h_x^2+\frac83 x^2h_x\mathcal I_R[d h_x]\right],
\end{equation}
with $r=r(g)$ from Eq.~\eqref{eq:auxiliary-system}. This is the flow used in
Sec.~\ref{sec:homogeneous-flow-main}.

\subsection{The flat flow for few and many cells}
\label{app:resolution-limits}

In this subsection we derive the leading fixed-point equations of the flat flow
when the number of cells $\widetilde v$ is small or large. In the flat sector
both spectral branches contribute near $x=0$ for $0<g_1<3/4$. With
$\lambda=1/\widetilde v$ the rate-independent part of the density in
Eq.~\eqref{eq:auxiliary-system} is
\begin{equation}
 \mathcal U^{(0)}=\frac{3}{2\pi\widetilde v}
 \left(\sqrt{1-\alpha-B^2}+\sqrt{1+\alpha-B^2}\right),\qquad
 \alpha=-\frac43(h_x+2xh_{xx}),\quad B^2=-\frac{16}{9}x h_x^2 .
 \label{eq:resolution-static-density}
\end{equation}
There is one square root for each branch, and each measures the extent of the
frequency interval on which the cutoff acts. Both limits follow from this
expression. For few cells the nonconstant couplings are small and the square
roots can be expanded. For many cells the fixed point approaches the edge of
the cutoff, $g_1=3/4$, where the second interval closes. In both limits the
rates of Eq.~\eqref{eq:auxiliary-system} contribute beyond leading order, as
stated below. The solutions at finite $\widetilde v$ in
Fig.~\ref{fig:volume-asymptotics} include all of them.

For small $\widetilde v$, put $h-g_0=\widetilde v f_N(x)+o(\widetilde v)$ with
$f_N=\sum_{n=1}^N a_nx^n$. The sum of the square roots is then
$2-B^2-\alpha^2/4+O(\widetilde v^4)$. Adding the canonical flow and dividing by
$\widetilde v$ gives the leading equations for the nonconstant coefficients,
\begin{equation}
 [x^n]\left\{2(xf_N'-f_N)+\frac{8}{3\pi}x(f_N')^2
              -\frac{2}{3\pi}(f_N'+2xf_N'')^2\right\}=0,\qquad 1\leq n\leq N .
 \label{eq:small-resolution-equation}
\end{equation}
Here $[x^n]$ denotes the coefficient of $x^n$. The first row gives
$a_2=a_1/3$ for $a_1\ne0$, and the closure $a_{N+1}=0$ selects $a_1$. The rates
do not change these equations at leading order: on the positive-$a_1$ branches
at fixed $N$, the rescaled normalization equations give
$\eta_\Omega=O(\widetilde v)$ and $c_j,d_j=O(\widetilde v^2)$, and their
contribution to the rescaled kinetic equations is $O(\widetilde v)$. At
$N=7,8$ the numerical solutions extend to $\widetilde v=10^{-4}$. At $N=15,16$
they reach $10^{-3}$, where the larger residuals in the highest coefficients
limit the accuracy of the full profile.

For large $\widetilde v$ the second square root in
Eq.~\eqref{eq:resolution-static-density} closes. Set
$\epsilon=\widetilde v^{-1/3}$, $z=x/\epsilon^2$ and write the leading
deformation as $h-g_0=3x/4+\epsilon^4\sigma_N(z)$, where
$\sigma_N=\sum_{n=1}^N \sigma_nz^n$. The first term is the value at the edge of
the cutoff; the second is the deviation from it, which depends on $x$ only
through $z$. The argument of the second square root becomes
\begin{equation}
 s=1+\alpha-B^2=\epsilon^2\mathscr E(z)+O(\epsilon^4),\qquad
 \mathscr E(z)=z-\frac43(\sigma_N'+2z\sigma_N'').
 \label{eq:boundary-resolution-support}
\end{equation}
The other square root tends to $\sqrt{2}$ and supplies the leading vacuum term
$g_0^*\sim3\sqrt{2}/(4\pi\widetilde v)$. Its field dependence and the auxiliary
terms enter the nonconstant flow at $O(\epsilon^5)$ or higher. At
$O(\epsilon^4)$ the fixed-point equation contains only the canonical flow and
the closing square root,
\begin{equation}
 [z^n]\left\{2(z\sigma_N'-\sigma_N)+\frac{3}{2\pi}\sqrt{\mathscr E(z)}\right\}
 =0,\qquad 1\leq n\leq N .
 \label{eq:boundary-resolution-equation}
\end{equation}
With $E_0^{(N)}=\mathscr E(0)>0$, the constant term of $\mathscr E$ fixes
$\sigma_1$, and the first two rows of
Eq.~\eqref{eq:boundary-resolution-equation} fix $\sigma_2$ and $\sigma_3$,
\begin{equation}
 \sigma_1=-\frac34 E_0^{(N)},\qquad \sigma_2=\frac18,\qquad
 \sigma_3=\frac{\pi\sqrt{E_0^{(N)}}}{60}.
 \label{eq:boundary-resolution-coefficients}
\end{equation}
In terms of the couplings, $g_n^*=\sigma_n\widetilde v^{\,2(n-2)/3}$ for
$n\geq2$ and $3/4-g_1^*=\tfrac34E_0^{(N)}\widetilde v^{-2/3}$. The closure
$\sigma_{N+1}=0$ determines $E_0^{(N)}$.
Figure~\ref{fig:volume-asymptotics} uses the larger positive root at each of
$N=7,8$. The full solutions extend to $\widetilde v=10^8$ on these branches.

Finally, we test whether a fixed point can instead stay away from the edge as
$\widetilde v\to\infty$. Take a regular profile
$h-g_0=g_1x+O(\widetilde v^{-1})$ at fixed $g_1$.
Equation~\eqref{eq:auxiliary-system} gives
$r=Q_0(g_1)/\widetilde v+O(\widetilde v^{-2})$. The coefficient that must
vanish in the $x$ row is
\begin{equation}
 \lim_{\widetilde v\to\infty}\widetilde v\,\beta_1
 =M_{1,0}(g_1)+2g_1Q_{0,\eta}(g_1)-\frac43g_1^2Q_{0,c_0}(g_1).
 \label{eq:regular-resolution-selector}
\end{equation}
Here $M_{1,0}$ is the coefficient of $x$ in the rate-independent density column
per unit $\lambda$. The right-hand side was positive at all 156 sampled values
in $10^{-4}\leq g_1\leq30$, with the edge $g_1=3/4$ excluded, so no zero was
found. Zeros between sample points remain possible.

\bibliographystyle{apsrev4-2}
\bibliography{references_final}

\end{document}